\documentclass[a4paper,11pt]{article}
\usepackage{jinstpub} 
\usepackage{lineno}
\usepackage{subfigure}
\usepackage{array}
\usepackage{threeparttable}

\title{Measurements of the scintillation signals in hydrogen-doped xenon gas for dark matter detection}

\author[a,b,1]{R.~Coronel,}\note[1]{Corresponding author.} \author[a]{A.~Wang,}
 \affiliation[a]{%
 Kavli Institute for Particle Astrophysics and Cosmology, Stanford University, Stanford, CA 94305, USA}
\affiliation[b]{SLAC National Accelerator Laboratory, Menlo Park, CA 94025, USA}%
 
\author[c]{Y.~Qie,}
\affiliation[c]{%
Department of Physics and Astronomy, The University of Rochester, Rochester, NY 14627, USA
}

\author[a,b]{A.~Ames,}

\author[a,b]{D. S.~Akerib,}

\author[a,b]{T.~Biesiadzinski,}

\author[d]{S.~Dey,}
\affiliation[d]{%
University of Oxford, Department of Physics, Oxford OX1 3RH, UK}

\author[a,b]{A.~Fan,}

\author[e]{N.~Giha,}
\affiliation[e]{%
 University of Michigan, Department of Nuclear Engineering and Radiological Sciences, Ann Arbor, MI, 48109, USA}

\author[a,b]{S.~Luitz,}

\author[b]{G.~Shutt,}

\author[a,b]{T.~Shutt}

\emailAdd{rcoronel@stanford.edu}

\abstract{Doping xenon detectors with lighter elements is a promising method to expand the reach of dark matter experiments to lighter particle candidates, but the effect of dopants on the xenon signal production process has not been well characterized under the relevant detector conditions and is challenging to simulate. In this work, we report measurements of the scintillation and ionization signals from $^{222}\text{Rn}$ alpha decays in xenon gas doped with up to 5\% hydrogen ($\text{H}_2$) by mole. We also report a measurement of the diffusion and drift velocity of electrons as a function of $\text{H}_2$ concentration, and discuss practical considerations for introducing $\text{H}_2$ gas into high-purity xenon time projection chambers. These results are instrumental in informing the viability of a xenon-hydrogen mixture as a particle detection medium.}


\begin{document}
\maketitle
\flushbottom

\section{\label{sec:intro}Introduction}

For over a decade, liquid xenon (LXe) experiments have led the search for weakly-interacting massive particle (WIMP) dark matter (DM) candidates with masses greater than $10~\text{GeV}/c^2$~\cite{XENON10_2008,XENON100_2016,LUX_2014,PandaXII_2020,XENON1T_2018,XENONnT_2025,PandaX-4T_2025,LZ_2025}. These experiments employ dual-phase xenon time projection chambers (TPCs), each with a liquid target and thin layer of gas at the top. Depending on the particle type, particles scattering in the liquid xenon will transfer significant energy to either the xenon nucleus or electron cloud. The subsequent nuclear or electron recoil electronically excites and ionizes additional xenon atoms, producing a prompt scintillation signal (S1) and a population of liberated electrons. The S1 is detected by photosensors, typically photomultiplier tubes (PMTs), while the electrons drift upward from the interaction site under an applied electric field. At the liquid surface, the electrons are extracted into a gas layer with higher electric field and produce a delayed electroluminescence signal (S2). The S2 PMT hit pattern indicates the $xy$ coordinates of the scatter, and the time between the S1 and S2 indicates its depth ($z$) in the liquid, which together allow for 3D position reconstruction. The ratio of S1 to S2 light, which differs for nuclear and electron recoils, is also used to discriminate WIMP DM scatters from electron or photon interactions in the detector. Current-generation experiments, including LUX-ZEPLIN (LZ), XENONnT, and PandaX-4T, utilize multi-tonne xenon targets that enable ultra-low-background WIMP searches through the selection of an inner fiducial volume with reduced external backgrounds~\cite{LZ_2025,XENONnT_2025,PandaX-4T_2025}.

However, xenon TPCs are less sensitive to scatters from DM candidates with masses less than $10~\text{GeV}/c^2$ due to their kinematic mismatch with comparatively heavy xenon atoms (131 amu). These particles typically transfer less than a few keV to the xenon nucleus, and therefore do not produce enough scintillation photons and ionization electrons to guarantee detectable S1 and S2 signals~\cite{szydagis2022review}. The addition of dissolved hydrogen or light hydrocarbons at the level of $\sim$1\% mole fraction (kg-scale total mass for a multi-tonne xenon detector) would provide a lighter target that increases the efficiency of energy transfer from DM candidates with masses as low as 50~$\text{MeV}/c^2$~\cite{Lippincott_2025}. Additionally, in a pure xenon detector, only about $20\%$ of the energy transferred to the xenon nucleus is detectable (note that this fraction varies as a function of the nuclear recoil energy), with the majority lost to heat. This effect is theoretically described by Lindhard, with modifications from Hitachi~\cite{lindhard,HITACHI2005247}, and has been experimentally probed with measurements compiled in Ref.~\cite{Chepel_2013}. For a hydrogen recoil, the large difference in mass between a hydrogen atom and a xenon atom indicates that this heat loss should be suppressed as the hydrogen atom transfers its energy to surrounding xenon atoms, with approximately 5 times more visible quanta predicted for the relevant energy range~\cite{Lippincott_2025}. Finally, hydrogen allows for improved sensitivity to spin-dependent DM-proton interactions through couplings to the single unpaired proton in the hydrogen nucleus.

Although light DM scatters on hydrogen produce more excited and ionized xenon atoms, the presence of a molecular compound is expected to inhibit signal propagation, reducing the observable S1 and S2~\cite{Lippincott_2025}. The feasibility of this proposal therefore relies on measurements of the S1 and S2 signal reduction as a function of the respective liquid and gas dopant mole fractions, as well as the solubilities of various hydrogen compounds in liquid xenon, which determine the dopant partitioning between liquid and gas phases. Solubility measurements have been performed for various light hydrocarbons, but at higher liquid mole fractions than we expect are tolerable due to signal reduction caused by the presence of the dopant~\cite{solubility_butane,solubility_ethane,solubility_methane}. Additionally, the effect of molecular hydrogen ($\text{H}_2$) doping in gaseous xenon (GXe) on the scintillation light yield and the number of electrons collected at a detector anode has been measured, but at higher pressures and reduced electric fields relative to those typically seen in xenon dark matter experiments~\cite{KOBAYASHI2004327,Tezuka2004}. The effect on the S2 electroluminescence signal, which is critical for position reconstruction and background rejection, has never been measured.

This paper describes measurements of the effect of $\text{H}_2$ doping on the S1 and S2 signals, as well as electron drift velocity and longitudinal diffusion, in a test TPC filled with GXe. Section~\ref{sec:h2effect} details the expected mechanisms which drive the signal reduction and change in electron transport properties, and Section~\ref{sec:exp} describes the experimental setup used to perform the measurements at SLAC National Accelerator Laboratory, including the test TPC design, gas handling system, and electronics. Section~\ref{sec:analysis_methods} discusses the datasets that were collected, the analysis cuts and corrections applied, and simulations conducted using Garfield++~\cite{Garfield} to probe the contribution of various effects due to $\text{H}_2$. Section~\ref{sec:results} presents our final results, and Section~\ref{sec:concl} provides a summary of this work and its impact on determining the feasibility of xenon-hydrogen mixtures for dark matter detection.

\section{\label{sec:h2effect}Effect of $\text{H}_2$ on electroluminescence and scintillation signals}

\begin{figure}[h]
\centering
\includegraphics[width=0.75\linewidth]{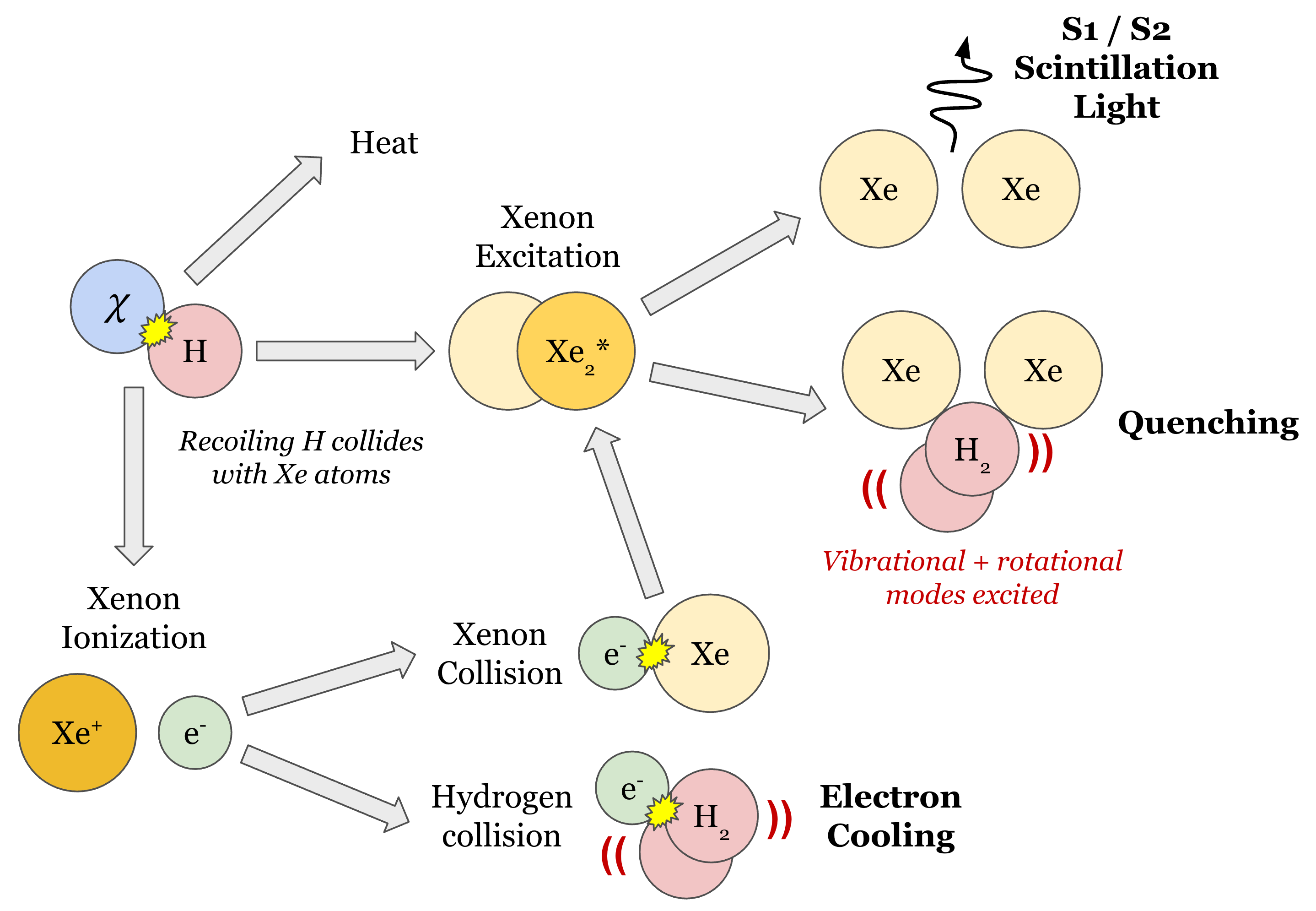}
\caption{Schematic of the typical S1 and S2 signal generation process in xenon, as well as avenues for signal loss via quenching and electron cooling. Quenching reduces the magnitude of both signals, while electron cooling affects only the S2 (ionization) signal.}
\label{fig:signal_loss}
\end{figure}

$\text{H}_2$ may negatively affect the S1 and S2 signal production process through a variety of mechanisms, which are summarized in Table~\ref{tab:h2-signal-effects} and also apply for light hydrocarbon dopants such as methane or ethane. As illustrated in Figure~\ref{fig:signal_loss}, typical S1 and S2 signal generation proceeds through the electronic excitation of xenon atoms, which combine with other xenon atoms to form excimers ($\text{Xe}_2^*$). These excimers de-excite and emit characteristic VUV light with a wavelength near 175~nm~\cite{olivermallory2025,xenon_light,xe-excimer-tdep}. Photoabsorption and photoionization of the $\text{H}_2$ molecule by xenon scintillation light, which would lead to a reduction in the number of detectable photons, is expected to be negligible, as the ionization energy and lowest excited energy states of $\text{H}_2$ are above the scintillation photon energy (approximately 7 eV) produced by the xenon excimer de-excitation \cite{h2-electron,olivermallory2025}. The rate of Penning transfer, a process in which excited xenon states could potentially lose energy through ionization of hydrogen, should also be negligible; the relevant xenon excitation energies are well below the ionization potential of $\text{H}_2$~\cite{NIST_ASD,NIST_ionization}. As $\text{H}_2$ is a non-polar molecule, we expect that electron attachment rates are negligible.

\begin{table}[htbp]
  \centering
  \begin{threeparttable}
    \caption{Mechanisms by which $\mathrm{H}_2$ doping may reduce S1 and S2 signal production; those expected to be dominant are in bold.}
    \label{tab:h2-signal-effects}
    \begin{tabular}{
      >{\centering}m{0.24\linewidth}
      >{\raggedright\arraybackslash}m{\dimexpr0.76\linewidth-4\tabcolsep\relax}
    }
      \hline\hline
      Signals reduced & \multicolumn{1}{c}{Mechanisms} \\
      \hline
      S1 and S2 & \textbf{Quenching}, photoabsorption*, photoionization*, Penning transfer* \\
      S2 only   & \textbf{Electron cooling}$^\dagger$, electron attachment* \\
      \hline\hline
    \end{tabular}
    \begin{tablenotes}[flushleft]
      \footnotesize
      \item[*] Negligible (see text)
      \item[\(\dagger\)] Leads to reduced excimer formation; in dual-phase TPCs may result in reduced electron extraction efficiency
    \end{tablenotes}
  \end{threeparttable}
\end{table}

The dominant signal loss mechanisms are therefore expected to be caused by the extra degrees of freedom in molecular gases.~Vibrational and rotational modes of $\text{H}_2$ can be excited through collisions with electronically excited xenon states (``quenching'') or with drifting electrons (``electron cooling''), shown in Figure~\ref{fig:signal_loss}~\cite{h2-electron}. Both excited state quenching and electron cooling can reduce the magnitude of the S2 electroluminescence signal, while the former can also impact the S1 signal. 
The main target of the measurement described in this manuscript is to probe these two effects. 

The electron cooling effect in gas mixtures is well-studied and modeled due to its relevance to traditional noble gas drift chamber performance~\cite{Magboltz_web,Rolandi:2008ujz}. Electron collisions with $\text{H}_2$ will reduce the average energy of electrons as they drift in an applied electric field. This reduction in energy is expected to result in significant S2 signal loss, as well as changes in the electron transport properties of the medium. We use Garfield++~\cite{Garfield} to simulate these effects. Section~\ref{sec:results} describes the simulation results and the predicted cooling effect, and compares the simulation to the difference between the S1 and S2 signal loss measurements. We note that in a dual-phase TPC, the reduced electron energy may also lead to reduced extraction efficiency from the liquid to the gas phase. This effect must be measured to demonstrate feasibility in a dual-phase LXe TPC, but in our gas phase setup, this is not an avenue for signal loss.

Quenching of electronically excited states by $\text{H}_2$ molecules is expected to be the other effect resulting in substantial signal loss. In principle, $\text{H}_2$ molecules can quench either the excited xenon atom states before excimer formation, or the excimer states. However, we expect that excimer quenching is the dominant effect since the $\text{H}_2$-xenon quenching timescales are much longer than the time it takes to form the excimers.\footnote{GXe measurements between 200 and 300 K report excimer formation rate constants through the three-body collision process on the scales of $10^{-31}~\text{cm}^6\,\text{s}^{-1}$~\cite{xe-excimer-tdep}, with a $T^{-1.7}$ temperature dependence. For GXe at a temperature of 178 K and a pressure of 1.8 bar absolute (bara) (assuming density scales as an ideal gas), this corresponds to a nanosecond timescale. Note that in dual-phase TPCs, the S1 light is produced in liquid rather than gaseous xenon. In liquid xenon, the timescale of exciton self-trapping (analogous to excimer formation in gaseous xenon) is on the order of a picosecond~\cite{exciton-trapping}.

We can then compare the existing data on the quenching rate constants for xenon excited states with $\text{H}_2$ to the timescale for excimer formation. The quenching rate constant for the lowest metastable state of xenon with $\text{H}_2$ has been measured to be 1.6$\times 10^{-11}~\text{cm}^3\,\text{s}^{-1}$ at 300 K~\cite{rate-constants}. Scaling this to 178 K assuming a $T^{1/2}$ dependence (the rate constant is calculated as an interaction cross section times the mean relative Boltzmann velocity), a GXe density of $16\times10^{-3}$ $\text{g}\,\text{cm}^{-3}$, and a $\text{H}_2$ concentration of 1\%  by mole results in a quenching timescale on the order of $100~\text{ns}$, which is much slower than the excimer formation nanosecond timescale. This estimate follows a similar calculation done for liquid argon due to nitrogen contamination~\cite{Acciarri_2010}.} As there are no existing measurements on quenching rate constants for xenon excimer states, the effect of this quenching cannot be reliably calculated and we will solely rely on the measurements from our test setup to probe the magnitude of this effect.

\section{\label{sec:exp}Experimental setup}

Measurements were conducted using a test stand based at the Liquid Noble Test Facility (LNTF) at the SLAC National Accelerator Laboratory. The test stand consists of a TPC, gas handling system, and data acquisition (DAQ) chain. The gas handling system was designed and built to inject xenon and meter in $\text{H}_2$ gas, circulate the mixture, and remove the $\text{H}_2$ from the xenon after a series of measurements. The system is instrumented with pressure and temperature sensors to monitor data-taking conditions, as well as a DAQ system to digitize and record signals from particle interactions for analysis. Special precautions for $\text{H}_2$ gas safety are briefly described here to inform what considerations should be taken for a potential future xenon-$\text{H}_2$ experiment.

\subsection{\label{sec:tpc}TPC design}

\begin{figure}[h]
\centering
\includegraphics[width=0.3\linewidth]{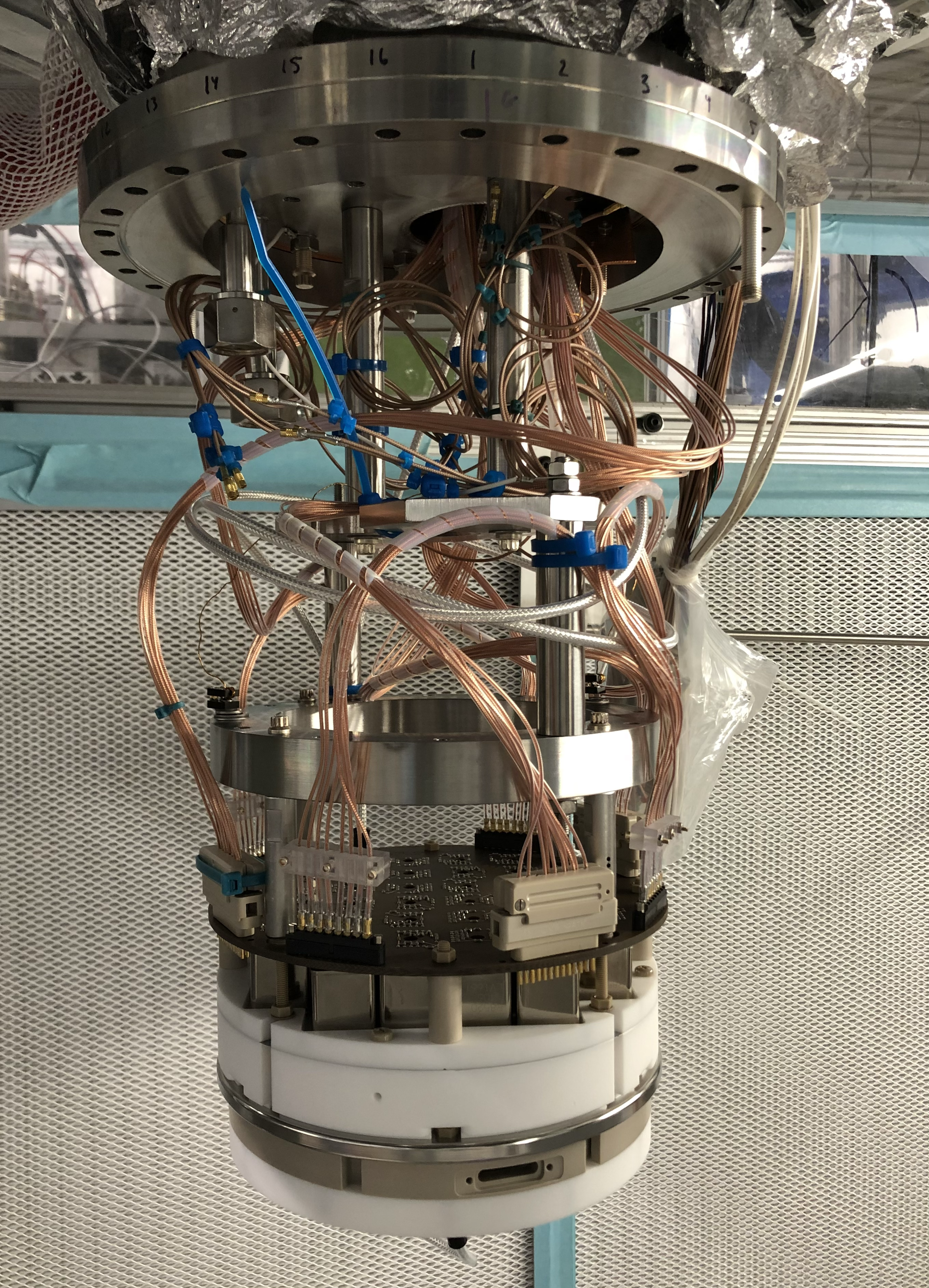}
\quad
\includegraphics[width=0.65\linewidth]{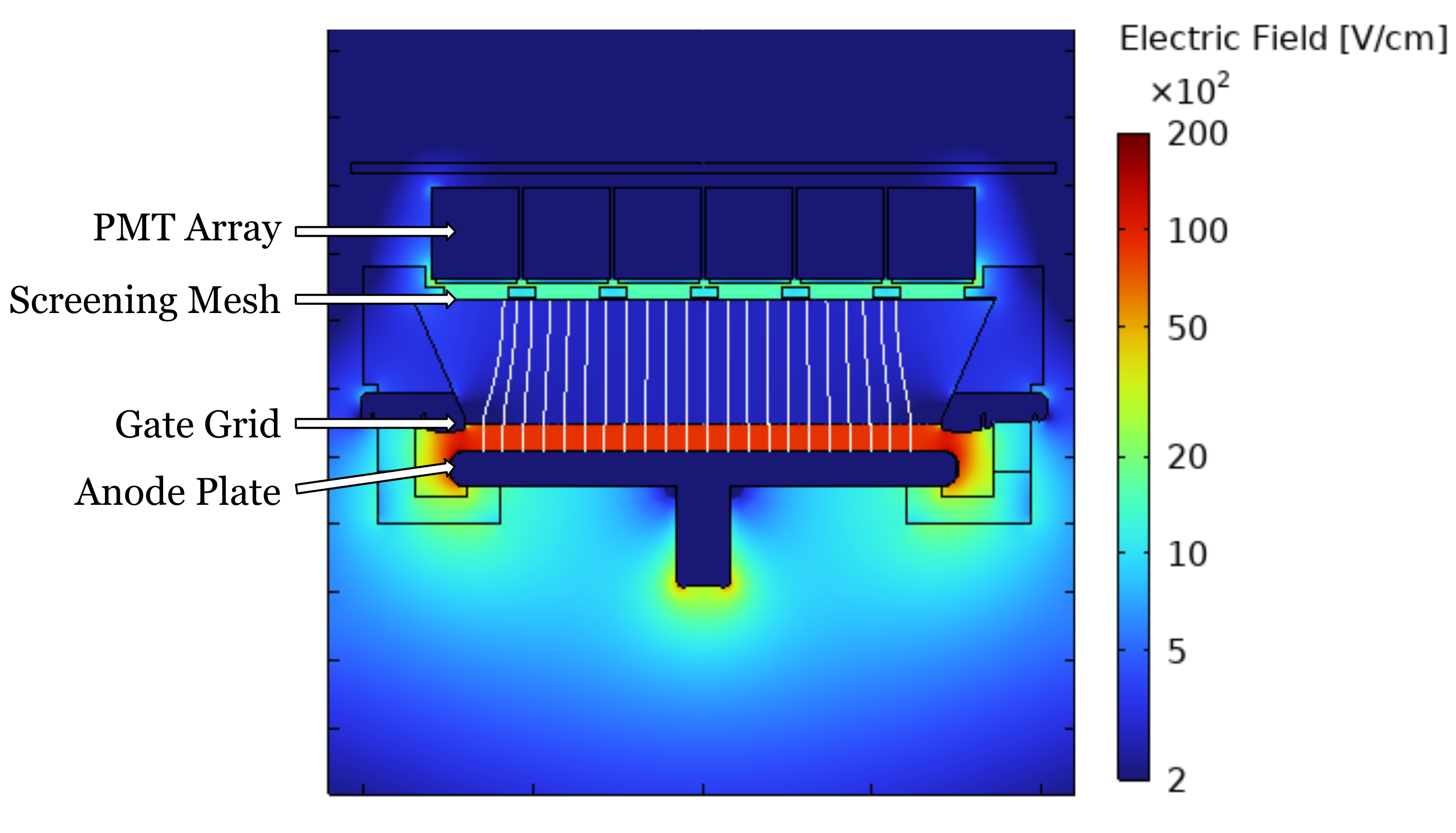}

\caption{Photograph (left) and electric field diagram (right) of the TPC. Electrons travel downwards through a 3.7 cm-tall drift region to the 8 mm-tall electroluminescence region. White streamlines indicate the mean paths of electrons originating at various points along the top screening mesh. Light is collected with an array of PMTs sitting above the drift region.}
\label{fig:tpc}
\end{figure}

The TPC used for this work was originally constructed to test the extraction region of the LZ experiment; further details are provided in~\cite{stifter-thesis}. Prior to the measurements described here, we modified the TPC to reduce the instrumented, or active, volume of xenon gas. Notably, as depicted in Figure~\ref{fig:tpc}, the direction of the applied electric field was reversed so that electrons drift downward and enter the electroluminescence region from above, rather than below as in dual-phase xenon TPCs. This modification does not affect the mechanics of signal production.

Figure~\ref{fig:tpc} displays a schematic of the TPC. Particles interact within a 3.7 cm-tall drift region in the shape of a truncated cone, where the bottom diameter is 14 cm and the top diameter is 17 cm. The drift region is defined by a lower stainless steel (SS) high voltage electrode held at 1 kV, which we refer to as the gate grid, and an upper SS screening mesh held at ground. This region is surrounded by Kapton-lined polytetrafluoroethylene (PTFE) walls to reflect xenon scintillation light. The bottom of the electroluminescence region is defined by a SS anode plate, which sits 8 mm below the gate grid and is held at $V_\text{a}$ = \{6, 7, 8\} kV. The electroluminescence region is surrounded by interlocking polyether ether ketone (PEEK) pieces, and is not light-tight due to the removal of sensors which were used in the previous LZ extraction region test. The gaps left after removal provide a path for xenon gas to flow in and out of the TPC, ensuring good mixing. COMSOL simulations~\cite{comsol_multiphysics}, shown in Figure~\ref{fig:tpc}, indicate that the average drift field is 276 V/cm and the average electroluminescence field is 8.64 kV/cm when the anode plate is held at 8 kV. An array of 32 1-inch Hamamatsu R8520-406 PMTs sits 4 mm above the screening mesh to detect S1 and S2 photons. The TPC structure hangs from a SS support ring, which in turn is suspended from the top flange of the SS detector vessel described in section~\ref{sec:gas}.

\subsection{\label{sec:gas}Gas handling}

\begin{figure}[h]
\centering
\includegraphics[width=0.98\linewidth]{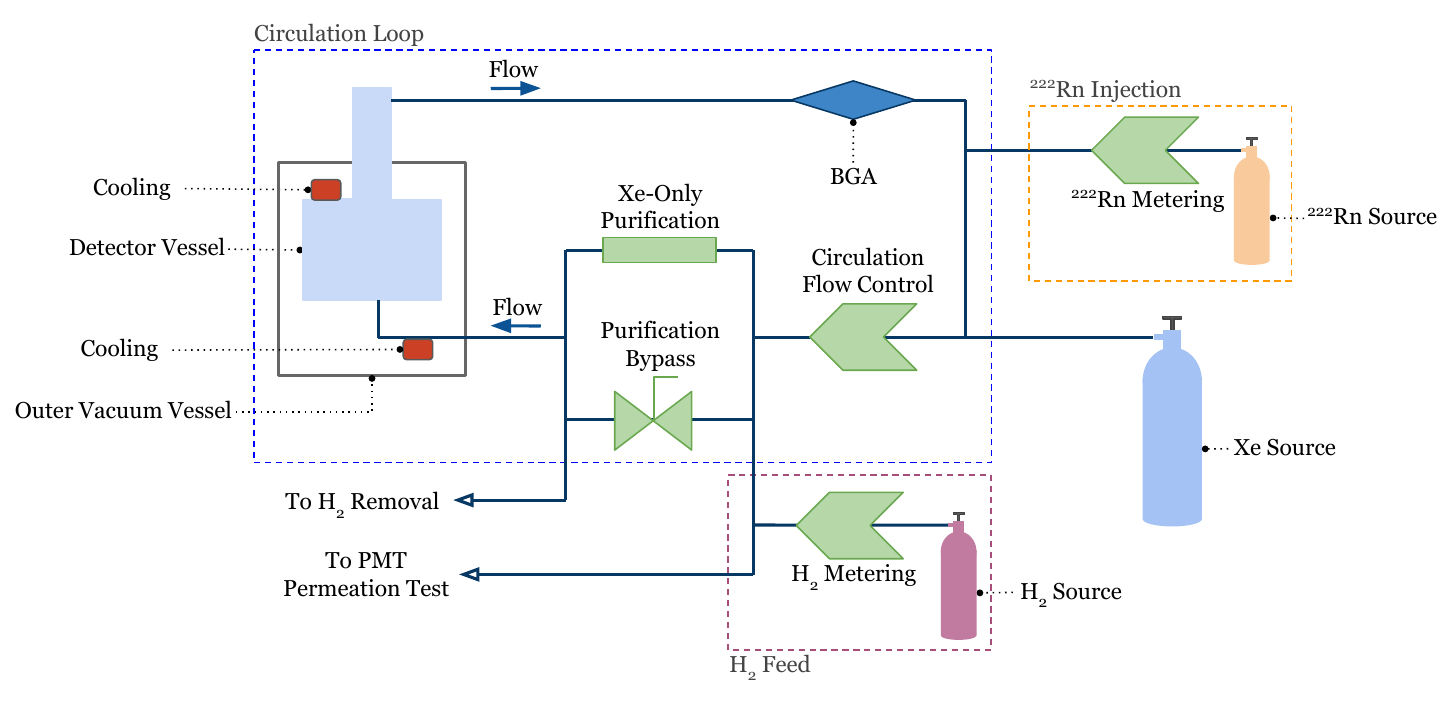}
\caption{Gas handling system surrounding the TPC, including functionality for Xe/$\text{H}_2$ addition and removal, $^{222}\text{Rn}$ source injection, detector cooling, and continuous gas circulation.}
\label{fig:schematic}
\end{figure}

The gas handling system, illustrated in Figure~\ref{fig:schematic}, was heavily modified with respect to the original setup to handle both xenon and $\text{H}_2$ gas. The system is constructed with welded SS tubing and Swagelok VCR metal seal fittings to ensure high-purity performance. The TPC is housed in a 12-inch diameter SS vessel with ports for high voltage, PMT signal/power, and instrumentation cabling. During operation, xenon is fed from a pressurized 4-liter SS cylinder into the detector vessel. We then circulate the xenon gas through the vessel using a KNF Neuberger double diaphragm pump~\cite{diaphragm-pump} and clean it using a SAES heated zirconium getter~\cite{getter} to reduce the concentration of electronegative impurities to less than a part per billion. The use of the getter is restricted to the xenon-only state to avoid the removal of hydrogen. Xenon gas enters the detector vessel from the bottom and exits from the top in the circulation loop. 

$\text{H}_2$ is injected using a dedicated feed line connected to the main circulation path, and removed using a flammable-safe scroll pump after freezing the xenon into a U-shaped liquid-nitrogen-cooled vessel. The $\text{H}_2$ feed line is also connected to a separate SS vessel, which was used to conduct a PMT permeation measurement in pure $\text{H}_2$ gas, described in Section~\ref{sec:h2}. After $\text{H}_2$ is added to the system, the zirconium getter is valved off and bypassed to prevent it from removing the $\text{H}_2$. Without active purification, there is potential for impurities to slowly ingress into the xenon-$\text{H}_2$ mixture. This is observed to impact the electron drift velocity and S2 width, although the impact for mixtures with high $\text{H}_2$ concentrations is small. The impurity ingress has a negligible effect on the S1 and S2 size; these effects are further described and quantified in Appendix~\ref{app:contamination}.

During data taking, we cool the detector to more closely mimic dark matter experimental detector conditions and to protect the PMTs by minimizing the rate of $\text{H}_2$ permeation into the PMT vacuum through their silica windows. Cooling power is provided by a thermosyphon system shared by test platforms at LNTF~\cite{whitis-thesis}, with two coldheads. One coldhead is coupled to the top detector vessel flange, while another is coupled to the inlet gas line and cools incoming gas as it flows into the detector vessel. Heaters and thermometers attached to the coldheads enable control of the temperatures. An outer stainless steel vessel serves as a vacuum jacket, which encompasses the mylar-wrapped detector vessel as well as the cooled section of the inlet gas line and both coldheads. A significant volume of xenon gas above the detector vessel is uninsulated and is therefore held at room temperature.

We perform the S1 and S2 measurements described in Section~\ref{sec:results} using mono-energetic 5.6 MeV alpha particles from $^{222}\text{Rn}$ decays. To inject $^{222}\text{Rn}$ into the detector, we employ a flow-through source injection system with an electroplated $^{226}\text{Ra}$ disk source from Eckert \& Ziegler. $^{222}\text{Rn}$ is allowed to accumulate in a source holder, and xenon is flowed through the holder and injected into the detector. $^{222}\text{Rn}$ has a half-life of 3.8 days and produces several additional alphas and betas in its subsequent decay chain. The continuous-slowing-down approximation (CSDA) range of 5.6 MeV alphas is approximately 1 cm at our xenon number density~\cite{astar}, which is well-contained in the detector. More details of the flow-through source injection system can be found in~\cite{stifter-thesis}.

\subsection{\label{sec:monitor}Monitoring and detector conditions}

The system is instrumented with an array of pressure sensors along the xenon circulation path and on top of the detector vessel. Temperature sensors are also affixed to the coldheads, the outside of the detector vessel wall, the exterior of the gas lines near the detector, and inside the vessel on top of a SS support structure from which the TPC hangs. We performed $\text{H}_2$ concentration measurements using an in-line SAES Binary Gas Analyzer (BGA), as well as  using the volume and initial pressure of the $\text{H}_2$ feed line.

The system was filled with gaseous xenon at room temperature, then cooled to approximately 190 K using the thermosyphons described in section~\ref{sec:gas}. After cooling, the xenon pressure was 2.15~bara. Using the internal temperature sensors, we estimate the final xenon density inside the detector at 18.6 g/l, which is approximately 10\% higher than the operating conditions of typical large-scale xenon detectors (1.8 bara at 178 K)~\cite{LZ_2023}. Throughout operations, an additional 5 standard liters of xenon was added to the detector incrementally via the flow-through source injection system discussed in section~\ref{sec:gas}. This is equivalent to a 2.5\% increase in xenon density over the course of the run. 

During data-taking, the gas mixture was circulated at approximately 5 standard liters per minute (SLPM). The detector pressure was monitored and found to increase by 0.01 bar over the course of each several-hour data acquisition, which corresponds to a temperature increase of 1.5 K inside the detector accounting for the uninsulated xenon volume. This prediction is consistent with the increase measured by the internal temperature sensors; the corresponding decrease in xenon density (as gas moves to the volume outside the TPC) is $0.4\%$.

\subsection{\label{sec:daq}Electronics and trigger}

High voltage is supplied to the gate grid and anode plate with a CAEN R1470ETD 8-channel power supply. The PMT high voltage is provided by a CAEN SY527 module, with the voltages set to roughly equalize the PMT responses to S2s from $^{222}\text{Rn}$ alpha interactions in pure xenon. We apply additional corrections in our analysis chain (Section~\ref{sec:analysis_methods}). Two PMTs had unstable baselines and were turned off before data-taking, bringing the total number of active channels to 30. The PMT signals are amplified with boards repurposed from the Large Underground Xenon (LUX) experiment with a 5x gain~\cite{lux_elx} and then fed into a 32-channel CAEN DT5560SE digitizer with a Xilinx Zynq-7000 System on a Chip (SoC) with custom firmware. Signals are digitized at a rate of 125 MHz using a 14-bit ADC. Events are recorded with a 40 $\mu s$ event window with the triggering pulse at 1.6 $\mu s$. An event must have at least three coincident PMT channels in a 8 ns coincidence window  (latched synchronously with a 125 MHz clock) above the baseline threshold to be recorded to disk.

\subsection{\label{sec:datasets}Datasets collected}

As noted in Section~\ref{sec:tpc}, we collected datasets in three field configurations with the anode plate held at $V_\text{a}$ = \{6, 7, 8\} kV, corresponding to an electroluminescence field $E_\text{e}$ = \{6.17, 7.41, 8.64\} kV/cm. The $\text{H}_2$ concentration was increased in ten steps from 0\% to 5\% mole fraction $\text{H}_2$, with the target injection amount for each step computed using the total system volume ($76\pm7$ liters) and xenon partial pressure (2.15--2.20 bara). To probe the impact of xenon number density on signal production, two additional datasets were collected at 5\% $\text{H}_2$ concentration and $E_\text{e}$ = 8.64 kV/cm with total system pressures of 2.08 and 1.14 bara after partial recovery.

\subsection{\label{sec:h2}Considerations for $\text{H}_2$ gas}

$\text{H}_2$ is highly flammable and forms explosive mixtures with air at concentrations from 4\% to 75\%. Consequently, a number of safety precautions were taken to prevent uncontrolled $\text{H}_2$ leakage into the atmosphere in the event of equipment failure or operator error. $\text{H}_2$ diffuses readily into many metals, reducing their ductility and causing them to crack at lower stress~\cite{CHEN2025789}. This embrittlement is less severe in SS~\cite{HERMS1999279} compared to nickel and nickel alloys, so the material was prioritized for $\text{H}_2$-wetted surfaces. In particular, we used SS for all Swagelok VCR gaskets and burst disks, which are thin and potentially prone to cracking. Burst disk outlet lines were routed outside the building to avoid $\text{H}_2$ buildup in an enclosed space. The inter-diaphragm space of the KNF Neuberger circulation pump was instrumented to monitor the leak rate of the xenon-$\text{H}_2$ mixture during operations and trigger safety interlocks in the event of pump failure, which could result in flammable gas contacting the hot pump motor.

\begin{figure}[h]
\centering
\includegraphics[width=0.7\linewidth]{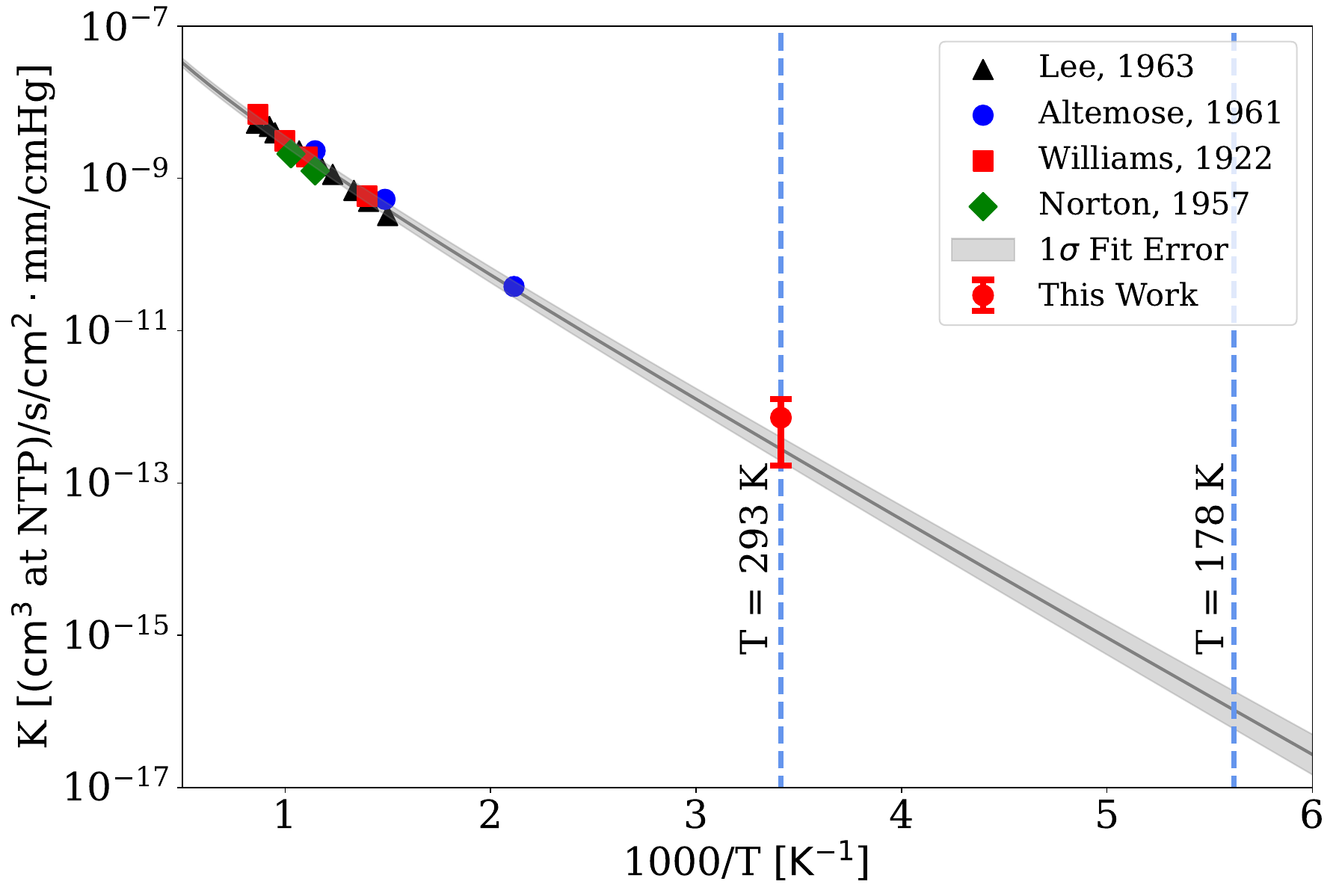}
\caption{Historical measurements~\cite{altemose-1961, norton-1957, lee-1963, williams-1922} of the permeation coefficient $K$ as a function of inverse temperature. All measurements are above 450 K, and extrapolation to relevant temperatures using a modified Arrhenius equation incurs significant uncertainty. In this work, we measure $K = 7.2 \pm 5.5 \times 10^{-13}$ ($\text{cm}^3 \text{ at NTP}$) $\text{s}^{-1}$ $\text{cm}^{-2}$ mm $\text{cmHg}^{-1}$ at a temperature of 293 K, which is consistent with the extrapolated prediction of $2.8^{+1.2}_{-0.8} \times 10^{-13}$.}
\label{fig:h2_results}
\end{figure}

$\text{H}_2$ is also known to permeate through fused silica glass (R8520-406 window material), which degrades the PMT vacuum quality. At a sufficiently high internal partial pressure, estimated on the order of $10^{-3}$ torr~\cite{et-report}, this results in a significant increase in the rate of afterpulsing~\cite{hamamatsu-pmt-handbook} and eventual electric breakdown between the PMT dynodes. $\text{H}_2$ permeation could therefore prove fatal for xenon experiments, rendering doping infeasible. The permeation coefficient $K$, which governs the rate of $\text{H}_2$ ingress at steady state, has been measured at temperatures above 450 K (Figure~\ref{fig:h2_results})~\cite{altemose-1961, norton-1957, lee-1963, williams-1922}. Extrapolation of this data using a modified Arrhenius equation~\cite{shelby-chapter1} predicts $K = 2.8^{+1.2}_{-0.8} \times 10^{-13}$ ($\text{cm}^3 \text{ at NTP}$) $\text{s}^{-1}$ $\text{cm}^{-2}$ mm $\text{cmHg}^{-1}$ at a temperature of 293 K, which corresponds to significant afterpulsing after a 3-day exposure to 1 bara of $\text{H}_2$ gas. However, as discussed in Appendix~\ref{app:h2_permeation}, this does not account for the rate of $\text{H}_2$ diffusion through the fused silica, which results in a significant time lag to reach steady-state permeation. 

To test the safety of our PMTs in a $\text{H}_2$ atmosphere, we exposed a PMT to 1 bara of pure $\text{H}_2$ gas in a separate SS vessel for a period of 100 days. As detailed in Appendix~\ref{app:h2_permeation}, the rate of afterpulsing was periodically monitored and observed to increase from $8.4 \pm 0.2$\% to $10.3 \pm 0.2$\%. Data points were fit to Eq.~\ref{eq:a1}, which accounts for the time lag due to diffusion, and the best-fit asymptotic rate of increase in the afterpulsing rate $\frac{dP}{dt}\bigr\rvert_{t\rightarrow \infty}$ was found to be $0.55 \pm 0.41$\% per day. Using the PMT geometry and integrated $e^{-}$--$\text{H}_2$ ionization cross-section from the photocathode to the first dynode, the corresponding value of $K$ was calculated, yielding $K = 7.2 \pm 5.5 \times 10^{-13}$. This value is indicated with a red point in Figure~\ref{fig:h2_results} and agrees with the extrapolation of historical data. Since $K$ and the diffusion rate are further suppressed by factors of $10^3$ and $10^5$, respectively, at the operating temperature of large-scale xenon detectors ($T = 178$ K), PMT failure from $\text{H}_2$ ingress should not pose a risk for these experiments.

\section{\label{sec:analysis_methods}Analysis chain, corrections, and simulations}

\subsection{\label{sec:reconstruction}Event reconstruction}

\begin{figure}[h]
\centering
\includegraphics[width=0.8\linewidth]{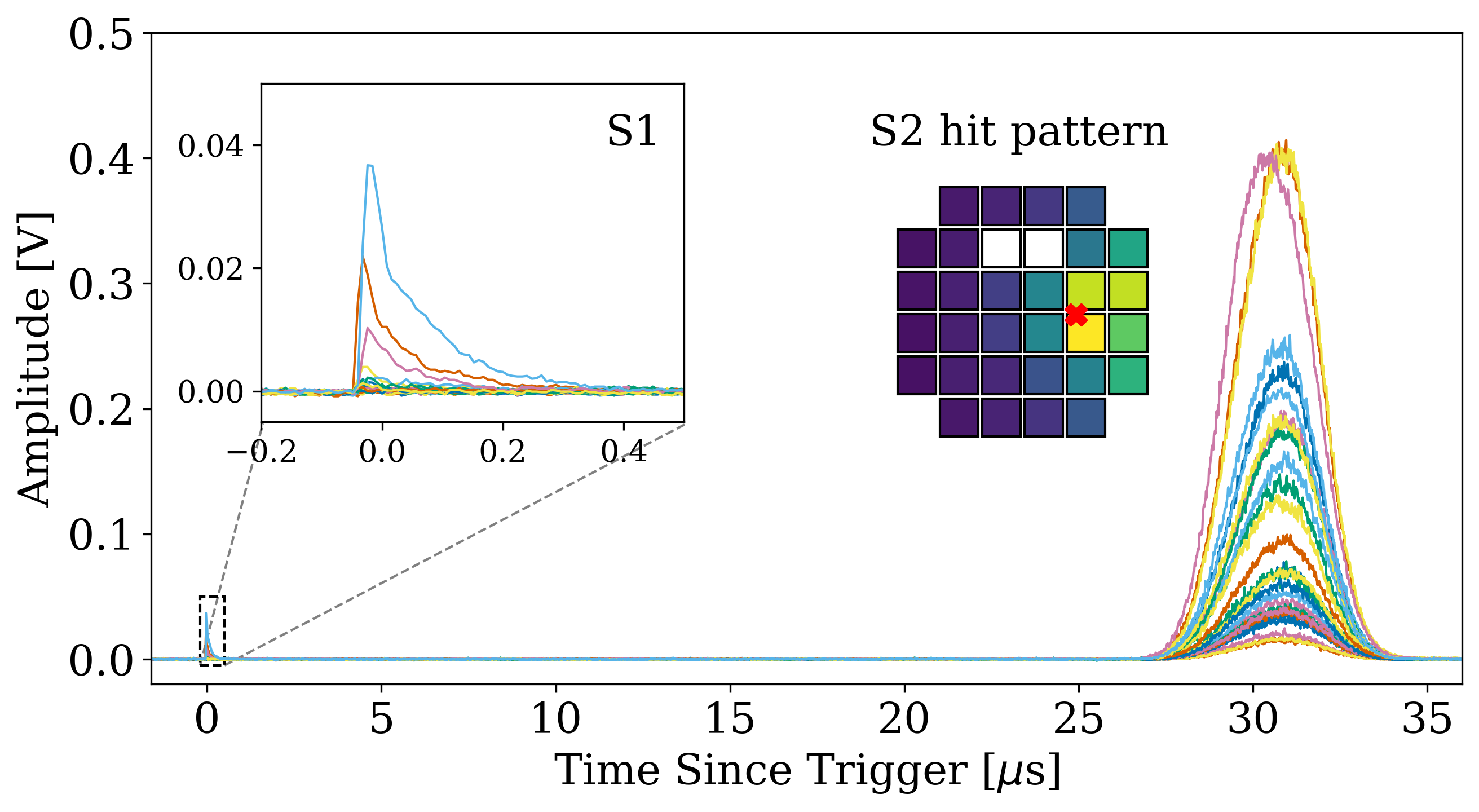}
\caption{Waveforms from all 30 active PMT channels for an event containing a $^{222}\text{Rn}$ decay, identified using our reconstruction algorithm. The left inset displays the S1 waveforms, which indicate that only three channels rise significantly above baseline during the pulse. The right inset shows the hit pattern of S2 light in the PMTs, along with the reconstructed $xy$ position of the event (red cross) using a center-of-mass algorithm. Two PMTs were turned off before data-taking.} 
\label{fig:waveform}
\end{figure}

Data files are processed using a custom analysis package based on the \textsc{strax} software~\cite{strax}, which identifies peaks in the waveforms, classifies peaks, and returns events containing single-particle interactions. Peaks require two coincident channels with signals at least 1.5 mV in amplitude, which is approximately 5x the baseline RMS noise. Peaks with time separation less than 32 ns (4 digitizer samples) are merged to account for amplitude fluctuations near the beginning and end of S1 and S2 pulses. Pulses are classified based on the ratio of integrated area to peak amplitude, where a lower area-to-amplitude ratio indicates a shorter, more S1-like, pulse. The final pulse classification threshold was tuned using xenon-only (0\% $\text{H}_2$) data with $E_\text{e}$ = 8.64 kV/cm, henceforth referred to as our ``baseline'' dataset. Finally, we define single-particle interactions as events containing exactly one S1 and one S2. An example event window containing an interaction identified using this algorithm is shown in Figure~\ref{fig:waveform}. As we require sensitivity to 5.6 MeV $^{222}\text{Rn}$ decays, our PMT gains are too low to distinguish individual photons and electrons. We therefore report pulse amplitudes in units of [V] and areas in [V$\cdot \mu$s].

A set of additional derived quantities are computed for each identified particle interaction. We describe the time profile of a given S1 or S2 using area-fraction-times (AFTs), which represent the time at which a specific fraction of the total pulse area is reached. We define the pulse arrival time to be the AFT10 (time at 10\% area), and the time separation, or ``drift time'', between the S1 and S2 to be the difference in their arrival times. The drift time is proportional to the distance traveled by the electrons from the interaction site to the electroluminescence region, which allows us to determine the vertical position of the event. We define the ``width'' of a given pulse as AFT90 $-$ AFT10, or the central 80\% of its area. S1 widths are typically $\mathcal{O}(100$ ns), while S2 widths are several $\mu$s. Finally, we utilize the distribution of S2 light, or ``hit pattern'', in the PMT array to estimate the $xy$ position of the interaction. Event positions are reconstructed using a simple center-of-mass algorithm and scaled linearly so that the outermost events occur at a radius corresponding to the physical edge of the detector. An example hit pattern and $xy$ position, corresponding to an event near the right edge of the detector, is shown in Figure~\ref{fig:waveform}.

\subsection{\label{sec:event_sel}$^{222}$Rn selection}

We apply a set of selections that leverage the TPC's 3D reconstruction capabilities to remove events near the edges of the detector. A vertical position cut removes events near the screening mesh where alphas embedded in the SS wires may degrade (lose energy). Similarly, a radial position cut removes events embedded in the PTFE walls.

\begin{figure}
\centering
\includegraphics[width=.49\textwidth]{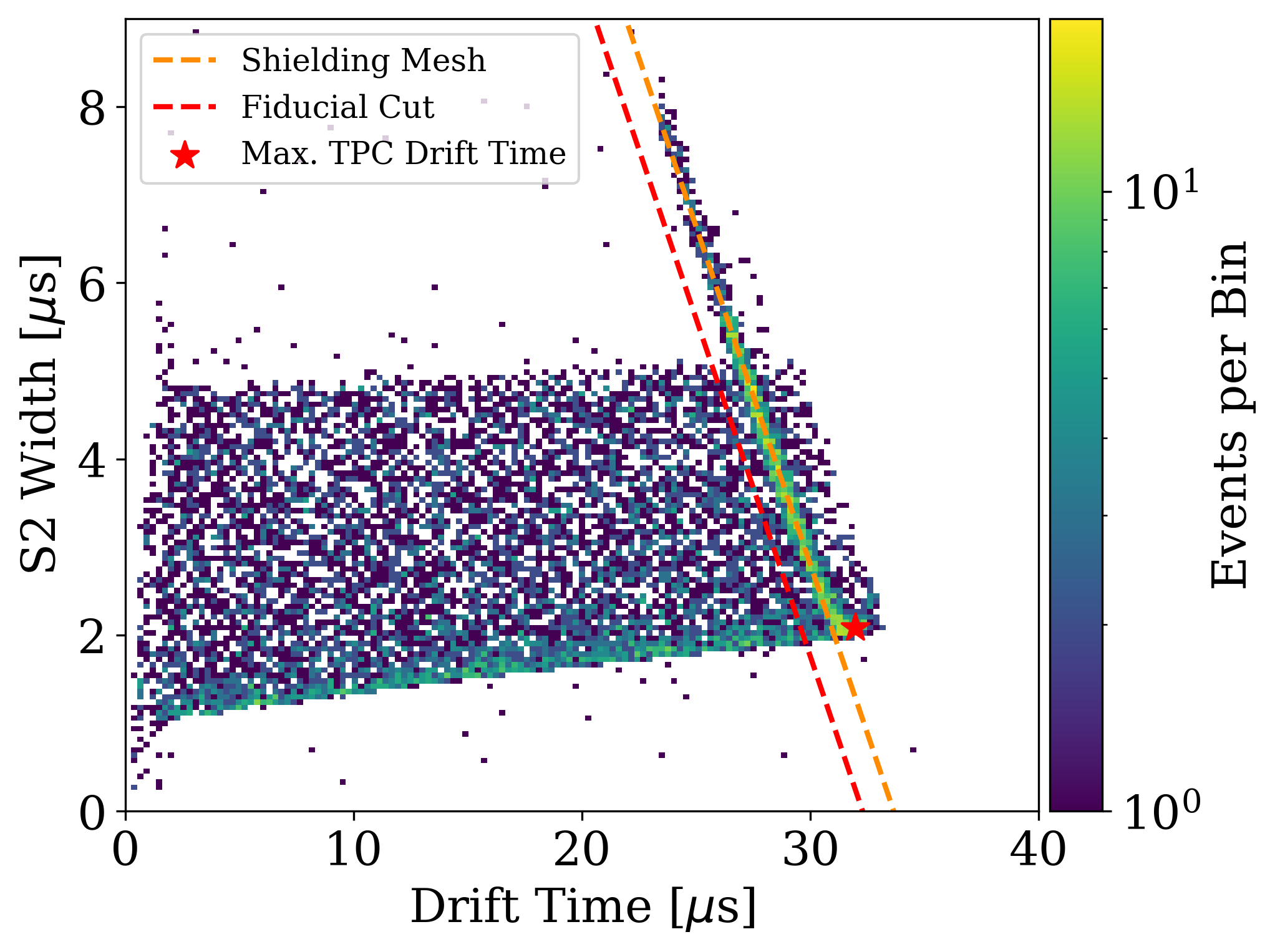}
\quad
\includegraphics[width=.47\textwidth]{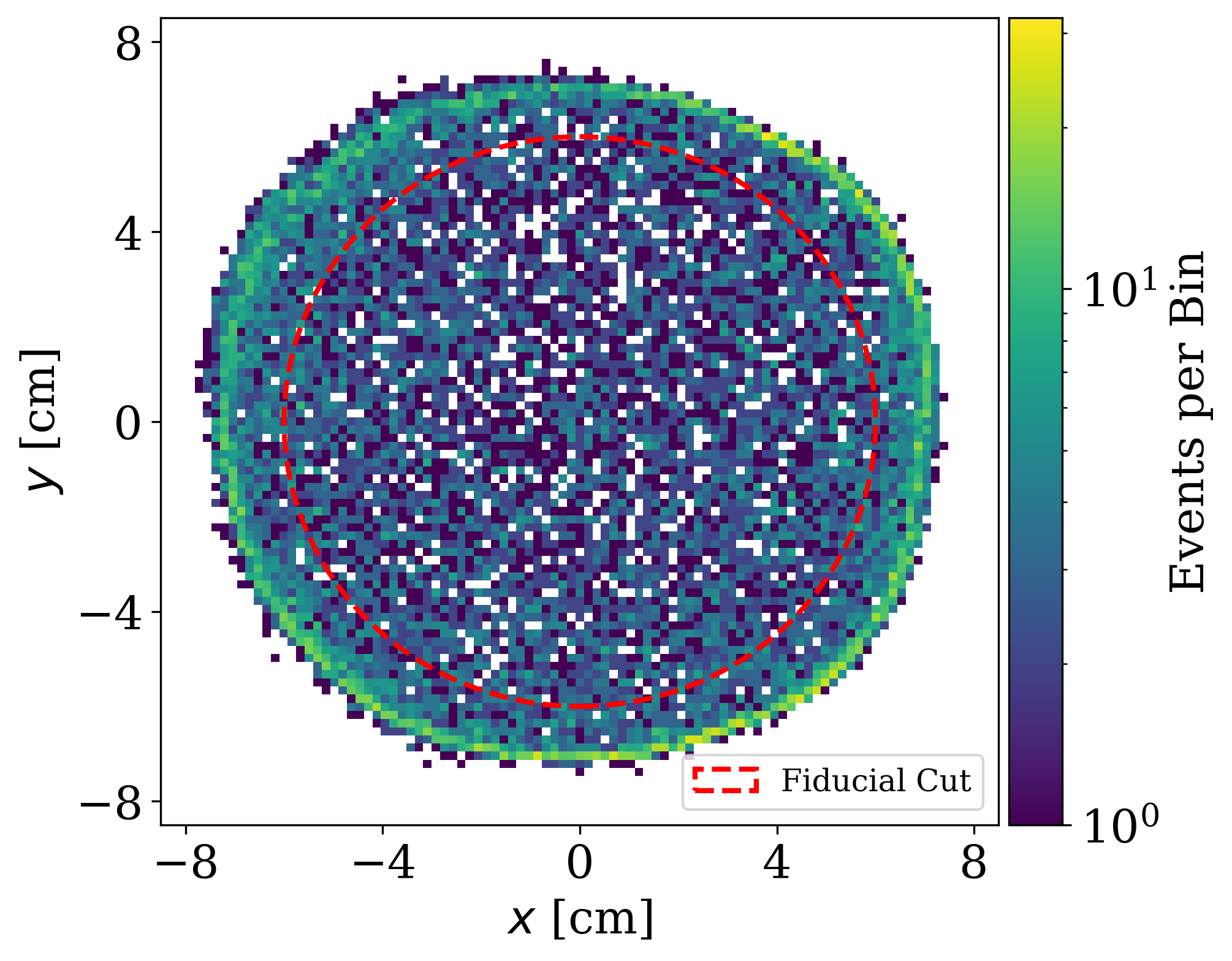}
\caption{Left: Distribution of S2 widths as a function of drift time for events in the baseline dataset. Events originating from the SS wire screening mesh are visible as an over-dense line at high drift time (orange dashed line). Computation of the maximum TPC drift time (red star), corresponding to the time for an electron to travel from the screening mesh to the gate, is detailed in Section~\ref{sec:drift_velocity}. Right: Radial positions of baseline events, with an over-density at large radii due to Rn-chain plate-out on the PTFE walls. Both: Selections (red dashed lines) are applied to remove events near the edge of the detector, where Rn-chain alphas may become degraded. 
\label{fig:Rn222_cuts}}
\end{figure}

These selections are illustrated in Figure~\ref{fig:Rn222_cuts}. The left panel shows the distribution of S2 widths as a function of drift time (vertical position) for all events in the baseline dataset. At a given drift time, the widths of S2s from high-energy alpha decays in a gaseous xenon TPC are strongly dependent on the orientation of their cm-length tracks. A vertical track, in which the alpha travels perpendicular to the grids, results in a trail of electrons that enter the electroluminescence region at staggered times, producing a wider S2. In contrast, the narrowest possible S2s come from completely horizontal tracks. The minimum width increases at longer drift times due to diffusion of the electron cloud, which is discussed in detail in Section~\ref{sec:diffusion}. We attribute the high-drift-time line (orange, dashed) to alpha decays from radon progeny $^{218}\text{Po}$ (6.1 MeV) and $^{214}\text{Po}$ (7.8 MeV), which plate out on the screening mesh at the top of the TPC~\cite{XENON_radon_red}. Electrons at the end of vertical, downward-pointing tracks travel shorter distances to reach the electroluminescence region, which reduces the apparent drift time and produces the observed inverse relationship with S2 width. The CSDA range at 7.8~MeV is 60\% higher than at 5.6 MeV ($^{222}\text{Rn}$ alpha energy), so the line extends to larger S2 widths. Since the distance between the screening mesh and gate grid is known, this feature provides an absolute normalization for the proportional relationship between event depth and drift time, or electron drift velocity. We select events (left of the red dashed line) that have drift times at least 1.4~$\mu$s shorter than the mean position of the screening mesh at their S2 widths, which corresponds to a deviation of 5$\sigma$. For datasets after $\text{H}_2$ injection resulting in a higher electron drift velocity, the required standoff decreases proportionally with the position of the screening mesh.

The right panel displays the distribution of S2 $xy$ positions in the baseline dataset. As with the screening mesh, radon progeny plate out on the TPC walls and produce an over-density of events at the largest radii. The azimuthal uniformity of the reconstructed wall radius indicates good response equalization among the 30 operational PMTs. A radial position selection, defined by the red dashed line, is applied to remove events with average positions within approximately 1 cm of the wall, where alphas may originate from or impact the wall and become degraded. After the fiducial selection, $^{222}\text{Rn}$ decays make up approximately 95\% of events in the TPC bulk, with an additional contribution from $^{218}\text{Po}$ that decays before plate-out.

\subsection{\label{sec:xenon}Spatial and drift time corrections}

\begin{figure}
\centering
\includegraphics[width=.46\textwidth]{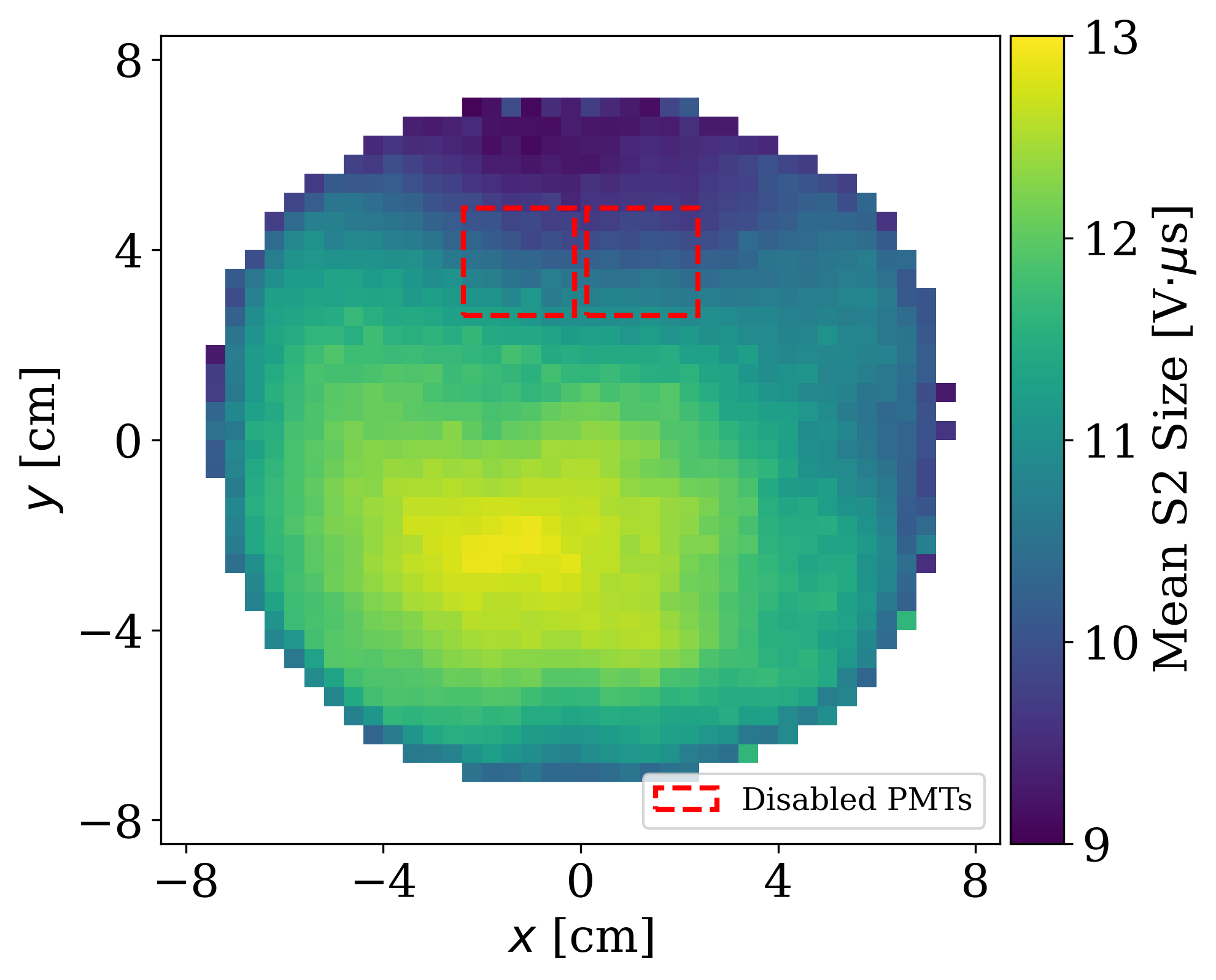}
\quad
\includegraphics[width=.50\textwidth]{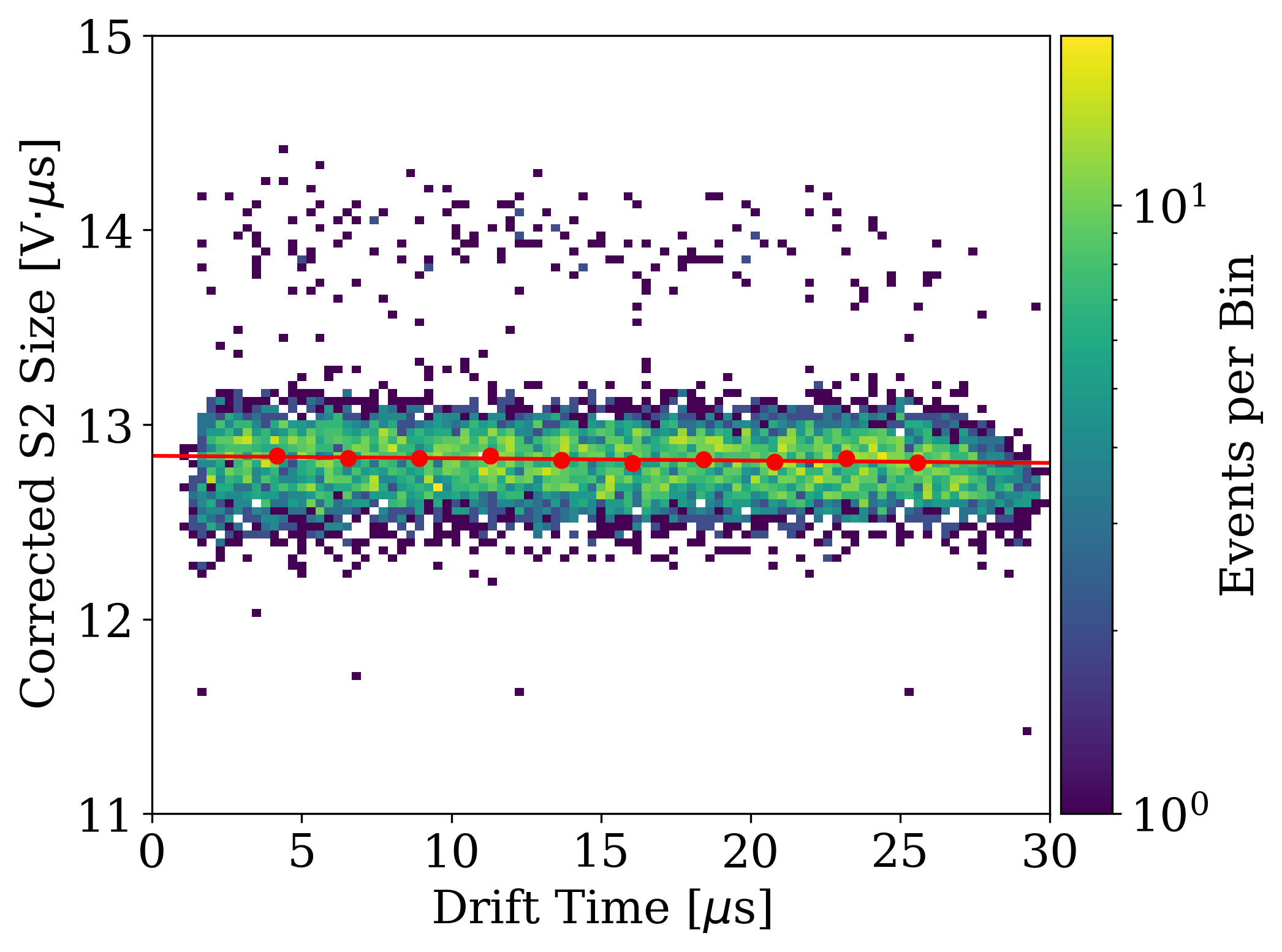}
\caption{Left: Mean S2 size as a function of $xy$ position, with the positions of the two disabled PMTs indicated by red dashed lines. Right: Distribution of corrected S2 sizes as a function of drift time for events in the baseline dataset. The $^{222}\text{Rn}$ population is fit with an exponential (red line) and the electron lifetime is determined to be $10.3^{+6.3}_{-2.8}$ ms.
\label{fig:Rn222_Corrections}}
\end{figure}

Position-dependent correction factors are applied to equalize the detector response to decays occurring at all $xyz$ locations. First, an S2 $xy$ correction is developed to account for residual variation in the PMT responses, as well as variation in the S2 light collection efficiency (LCE). The mean S2 size (integrated area) of events passing the vertical fiducial selection is computed for a series of $xy$ bins and shown in the left panel of Figure~\ref{fig:Rn222_Corrections}. Events with positive reconstructed $y$ positions have smaller S2 sizes due to the two disabled PMTs, whose locations are marked by the red dashed lines. Additionally, S2 sizes decrease at larger radii, which we interpret as a combination of decreased LCE and alpha degradation from interactions with the TPC walls. The S2 $xy$ correction map is computed by dividing the mean S2 size in each bin by the average of the four highest bins, then taking the inverse.

An additional S2 correction is applied to account for the characteristic time until drifting electrons are captured by electronegative impurities in the xenon gas (including $\text{O}_2$, $\text{CO}_2$, and $\text{H}_2\text{O}$), known as the electron lifetime (EL)~\cite{APRILE1991343}. At longer drift times, a larger fraction of electrons are captured before reaching the electroluminescence region, reducing the S2 signal. This correction is derived by plotting the distribution of $xy$-corrected S2 sizes for events in the baseline dataset that pass both position selections as a function of drift time, shown in the right panel of Figure~\ref{fig:Rn222_Corrections}. The dominant $^{222}\text{Rn}$ and sparse $^{218}\text{Po}$ populations are both visible, with the expected $(6.1-5.6)/5.6 \sim 9\%$ size differential. The distribution of $^{222}\text{Rn}$ S2 sizes in each of 10 uniform drift time bins is fit with a Gaussian, and the bin means are fit with an exponential. Since the gas was actively purified in the xenon-only state as discussed in Section~\ref{sec:gas}, the best-fit EL is $10.3^{+6.3}_{-2.8}$ ms, which is much longer than the maximum TPC drift time. Over the course of data-taking, the gas purity degraded significantly to $22.4 \pm 0.7$ $\mu$s, likely due to a combination of detector materials outgassing and impurities in the injected $\text{H}_2$ itself. The EL correction is computed for a given drift time in each dataset by taking the inverse of the best-fit fractional signal loss with respect to a zero-drift event.

Similar spatial corrections are applied to S1s. Since S1 light is produced at all vertical positions in the TPC, in contrast to S2 light which is only produced in the relatively thin electroluminescence region, the S1 LCE depends on $z$ in addition to $x$ and $y$. In particular, the walls and SS anode plate have poor reflectivity, so events close to the PMT array have a larger solid angle for light collection and thus higher LCE. An exception to this trend occurs for events directly below a disabled PMT, since photons absorbed by its photocathode are not detected. Due to these effects, a full set of $xyz$ voxels is employed for the S1 correction. For $\text{H}_2$ datasets with increased electron drift velocity, the drift times corresponding to the edges of each $z$ bin are maintained at constant fractions of the screening mesh drift time.

\begin{figure}[h]
\centering
\includegraphics[width=0.7\linewidth]{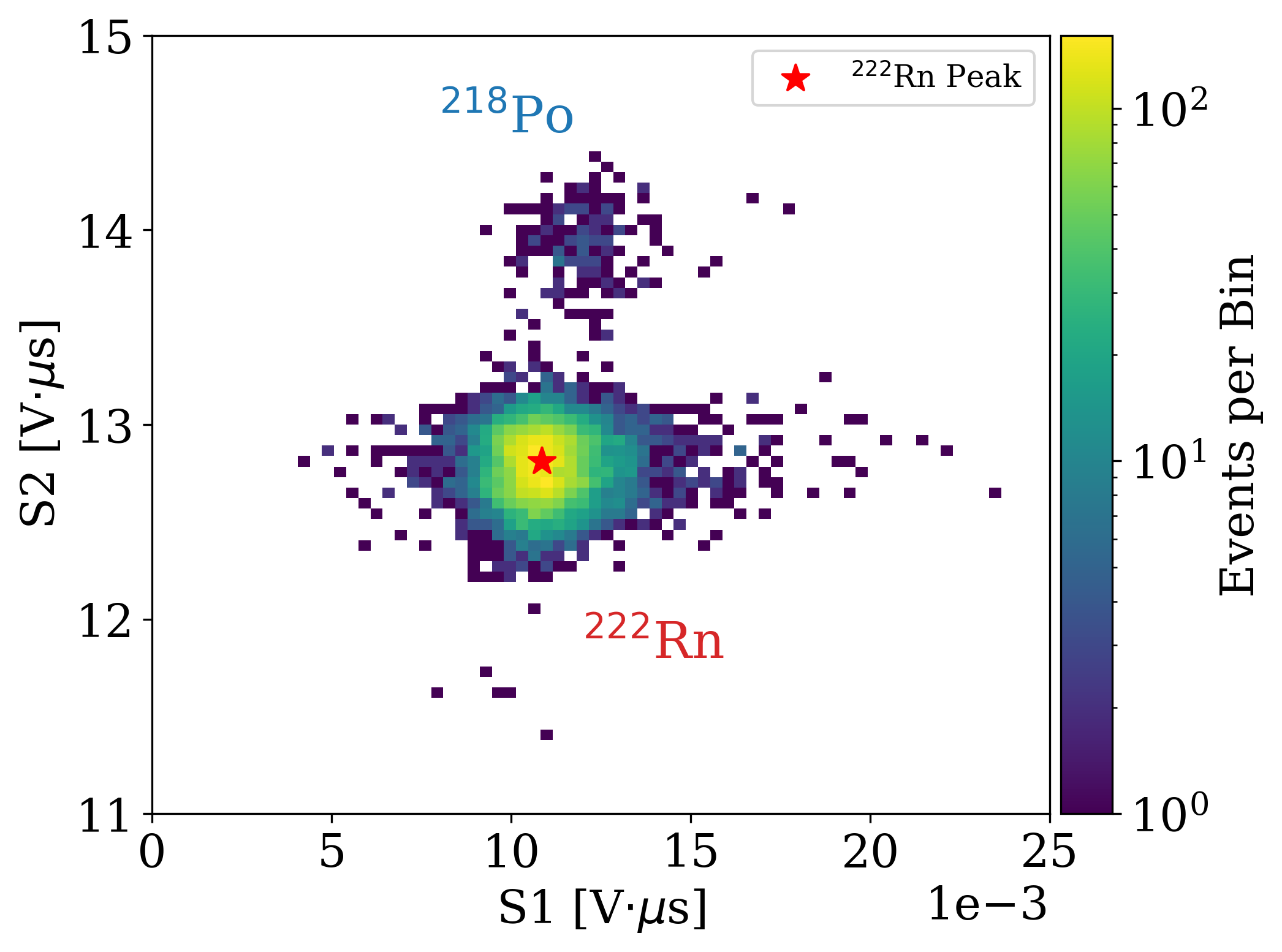}
\caption{$^{222}\text{Rn}$ and $^{218}\text{Po}$ populations from the baseline dataset in S1-S2 space after the application of all corrections. The $^{222}\text{Rn}$ peak (red star) is determined with gaussian fits to the one-dimensional S1 and S2 projections.}
\label{fig:rn-peak}
\end{figure}

After all selections and corrections are applied, the $^{222}\text{Rn}$ alpha distribution is well-localized in S1-S2 space, as shown in Figure~\ref{fig:rn-peak}. Gaussian fits are performed using the one-dimensional S1 and S2 area distributions, and the resulting peak position for the baseline dataset is indicated by the red star. This procedure, adjusted to account for variable electron drift velocity as a function of $\text{H}_2$ concentration, is repeated for each collected dataset to produce the results in Section~\ref{sec:results}.

\subsection{\label{sec:nonlinearity}Area-dependent corrections}

We require additional nonstandard corrections to equalize PMT responses (gains) across a wide range of pulse sizes due to signal degradation from $\text{H}_2$ doping. Prior to data collection, PMT responses were set to accommodate a factor of $10^3$ signal loss with respect to baseline S2s. However, three PMTs exhibited significant response non-linearity in this regime due to saturation~\cite{hamamatsu-pmt-handbook}, which required their voltages to be further increased to maintain equalization. Since saturation effects are not present for smaller pulses, the responses of the affected PMTs were significantly larger than other PMTs for S1s and $\text{H}_2$-doped S2s. To mitigate this effect, a correction was derived by comparing the distribution of S2 sizes in each channel across a variety of datasets with different $\text{H}_2$ concentrations. Comparisons were performed within five radial subgroups, each containing 4--8 PMTs with equivalent geometric LCE. Area-dependent correction factors were defined for each dataset to equalize the pulse size distributions within each subgroup, and the final correction was computed using a weighted average of all datasets. 

\begin{figure}[h]
\centering
\includegraphics[width=0.7\linewidth]{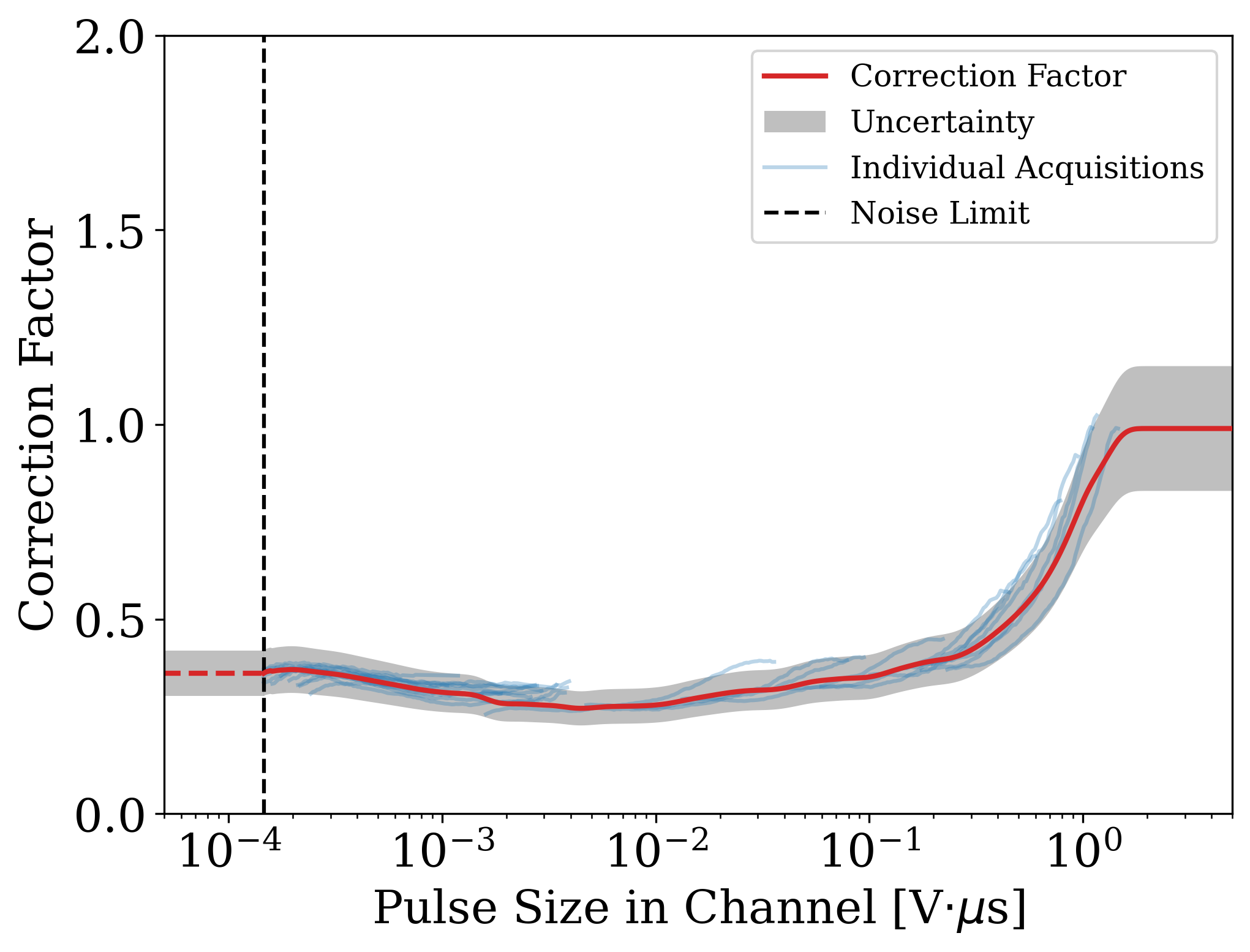}
\caption{PMT non-linearity correction (red line) for a channel with reduced saturation threshold. The PMT response is larger than expected for pulses smaller than baseline S2s, and therefore requires a correction factor less than one. Contributions from individual datasets are shown in light blue, and the grey band corresponds to the count-weighted standard deviation from all datasets.}
\label{fig:nonlinearity}
\end{figure}

An example correction spectrum for a saturated PMT is shown in Figure~\ref{fig:nonlinearity}, with contributions from individual datasets in light blue. The PMT response is approximately 3x larger than desired (correction factor of 1/3) until saturation begins at $\sim$0.1 V$\cdot \mu$s, and is equalized at the maximum baseline S2 response of $\sim$1 V$\cdot \mu$s. Mild distortions of the correction factors in the low- and high-area tails of each individual dataset are due to baseline shifts and LCE variability at the detector edge, respectively. These tails are de-weighted when computing the final correction and lie within its assigned uncertainty, indicated by the shaded grey region. The non-linearity correction is applied to S1s and S2s in all datasets.

Additional corrections are applied to small S2s that do not produce significant signal above the electrical noise in all channels, which occurs at areas less than $\sim$5\% of the baseline average. Noise fluctuations introduce variance in the S2 pulse areas and impact their reconstructed $xy$ positions, which can alter assigned $xy$ correction factors. To correct for this effect, a ``limited'' $xy$ position is computed for each event by discarding channels with total contributed area below an empirically-determined noise threshold ($\sim$$1.5 \times 10^{-4}$ V$\cdot \mu$s). Next, equivalent limited positions, with identical channels discarded, are computed for S2s in the baseline dataset. A corrected position for the event is then determined by averaging the true positions of the baseline S2s with the closest limited positions. Corrected area contributions for each discarded channel below the noise threshold are determined using the fraction of total area in that channel from the same baseline S2s. Similar corrections cannot be applied to S1s because there is no available reference dataset in which S1s are large enough to produce signal in all channels. As a result, the distribution of S1 sizes is significantly wider than S2s, even at an equivalent mean.

\subsection{\label{sec:uncertainty_source}Statistical and systematic uncertainties}

We consider a range of statistical and systematic uncertainties related to our measurements of $\text{H}_2$ concentration, as well as mean S1 and S2 responses. As discussed in Section~\ref{sec:monitor}, the injected $\text{H}_2$ concentration was calculated using the volume and initial pressure of the $\text{H}_2$ feed line compared to the total system volume, and was continually monitored with the in-line BGA. The BGA reported 10--20\% higher $\text{H}_2$ concentrations after all injections, with the discrepancy exceeding the combined uncertainties from both methods. Since we did not perform a direct BGA calibration with a known gas mixture, we cannot rule out systematic errors in the BGA measurement. Therefore, we choose to use the $\text{H}_2$ feed volume and pressure measurement as the central value, and incorporate its discrepancy with the BGA measurement as an additional systematic error.

We estimate uncertainties in the mean S1 and S2 responses due to variation in the xenon number density within each dataset, statistical errors on the 1D gaussian fits, and uncertainty in the PMT non-linearity correction factor, which is indicated by the shaded grey region in Figure~\ref{fig:nonlinearity}. The observed 1.5 K detector temperature increase during each dataset corresponds to a 0.4\% reduction in xenon number density, which is predicted to increase (decrease) the number of electrons (photons) produced at the interaction site by $^{222}\text{Rn}$ alphas by 0.2\% in pure xenon gas, as determined using the Noble Element Simulation Technique (NEST) package~\cite{NEST_240}. Additionally, the S2 yield in the electroluminescence region is predicted to increase by 0.2\% based on historical data~\cite{Monteiro_2007}. After spatial and drift time corrections, S1 and S2 peaks are well-localized and fit errors range from 0.05--0.5\%. The uncertainty due to the non-linearity correction is conservatively bounded by assuming that errors within each channel are fully correlated, sampling sets of new correction factors, and computing the spread of the resulting mean pulse sizes. The resulting errors range from 1.8--2.2\% for S1s and S2s in all datasets. The three sources of error are assumed to be independent and are added in quadrature to obtain the final signal size uncertainties.

\subsection{\label{sec:sim}Simulations}

Garfield++ is a simulation framework for particle detectors based on ionization measurements in gases and semiconductors~\cite{Garfield}. Garfield++ has been widely used to predict electroluminescence yields in noble gases, such as xenon, argon, and neon~\cite{Garfield_electroluminescence}, and to evaluate electron transport properties, including drift velocity, in various gas mixtures~\cite{Magboltz1999}. The detector medium can be defined as an arbitrary gas mixture, and the electric field can be specified either analytically or through an externally generated field map. 

In this work, Garfield++ is used to simulate the electroluminescence region of the TPC to estimate the electroluminescence yield for different H$_2$ concentrations and to evaluate the corresponding impact on the observed signal size. Specifically, the electron cooling effect is simulated in Garfield++, though the quenching effect is not included. In addition, simulations of the drift region are performed to obtain macroscopic electron transport parameters, including the electron drift velocity and longitudinal diffusion coefficient. These simulations are also used to estimate the level of contamination in the TPC and its impact on signal. 

\subsubsection{\label{sec:sim-extraction region} Simulation of the electroluminescence region}

To simulate the electroluminescence region, we model the system as two infinite parallel plates separated by a gap corresponding to the distance between the anode and gate electrodes. Edge effects are therefore not included in the simulation. Primary electrons are generated at the bottom plate, and 1000 electrons are simulated for each configuration. The electric field, temperature, and pressure are set to match the experimental conditions. In particular, the temperature is set to 192.1~K, corresponding to the average value measured by the sensors in the setup. The pressure is taken from the readings of the pressure transducer and ranges from 2.15 to 2.3~bara depending on the H$_2$ concentration.

In the simulation, each electron's initial energy is sampled from an energy distribution corresponding to the specified reduced electric field. As electrons propagate through the electroluminescence region, the simulation tracks their trajectories under the applied electric field and considers individual collisions with gas molecules. Each collision is classified as elastic scattering, excitation, ionization, or other inelastic scattering. The electron collision cross sections are provided by Magboltz~\cite{Magboltz1999}. The cross section models account for anisotropic elastic scattering in both Xe and H$_2$, as well as rotational excitations and de-excitation and vibrational excitation of H$_2$. In particular, the low energy rotational and vibrational excitation channels account for the electron cooling effect discussed in Section~\ref{sec:h2effect}. For every interaction, the gas species involved is selected according to the ratio of concentrations of the gas mixture. The electron cooling effect introduced by H$_2$ is thus accounted for in the simulation.

From the simulation, we obtain the distribution of vacuum ultraviolet (VUV) photon yields per electron. The mean number of VUV photons produced per electron and the corresponding standard deviation are then extracted from this distribution. The reduction in electroluminescence signal size for different H$_2$ concentrations is quantified by the ratio of the mean VUV photon yield per electron obtained for a given H$_2$ concentration to that obtained for pure xenon. We note that the Garfield++ electroluminescence simulation does not include the effect of quenching, and therefore the impact of H$_2$ on the light yield is expected to be underestimated in this model.

\subsubsection{\label{sec:sim-drift region} Simulation of the drift region}

For the drift region, the simulation is used to determine macroscopic electron transport parameters and their dependence on the H$_2$ concentration in the gas mixture. Since the focus is on macroscopic transport properties and a uniform electric field is assumed, the detector geometry is not explicitly modeled. The simulation is defined by the electric field strength, pressure, temperature, and gas composition. The temperature and pressure are set to match the experimental conditions, following the same procedure as described for the electroluminescence region. 

Electron transport in Garfield++ is simulated using the Magboltz package~\cite{Magboltz_web}, which solves the Boltzmann transport equation for electrons in gas mixtures under applied electric and magnetic fields. Magboltz calculates electron scattering cross sections for each gas species and uses a Monte Carlo approach to simulate electron trajectories, including elastic and inelastic collisions. From these simulations, macroscopic transport coefficients are obtained. In this work, we extract the electron drift velocity, as well as the longitudinal diffusion coefficients. The simulation results are compared with experimental measurements in Sec.~\ref{sec:drift_velocity} and Sec.~\ref{sec:diffusion}. 

\section{\label{sec:results}Results}

\subsection{\label{sec:s1s2_size}S1 and S2 dependence on $\text{H}_2$ concentration}

\begin{figure}[h]
\centering
\includegraphics[width=0.7\linewidth]{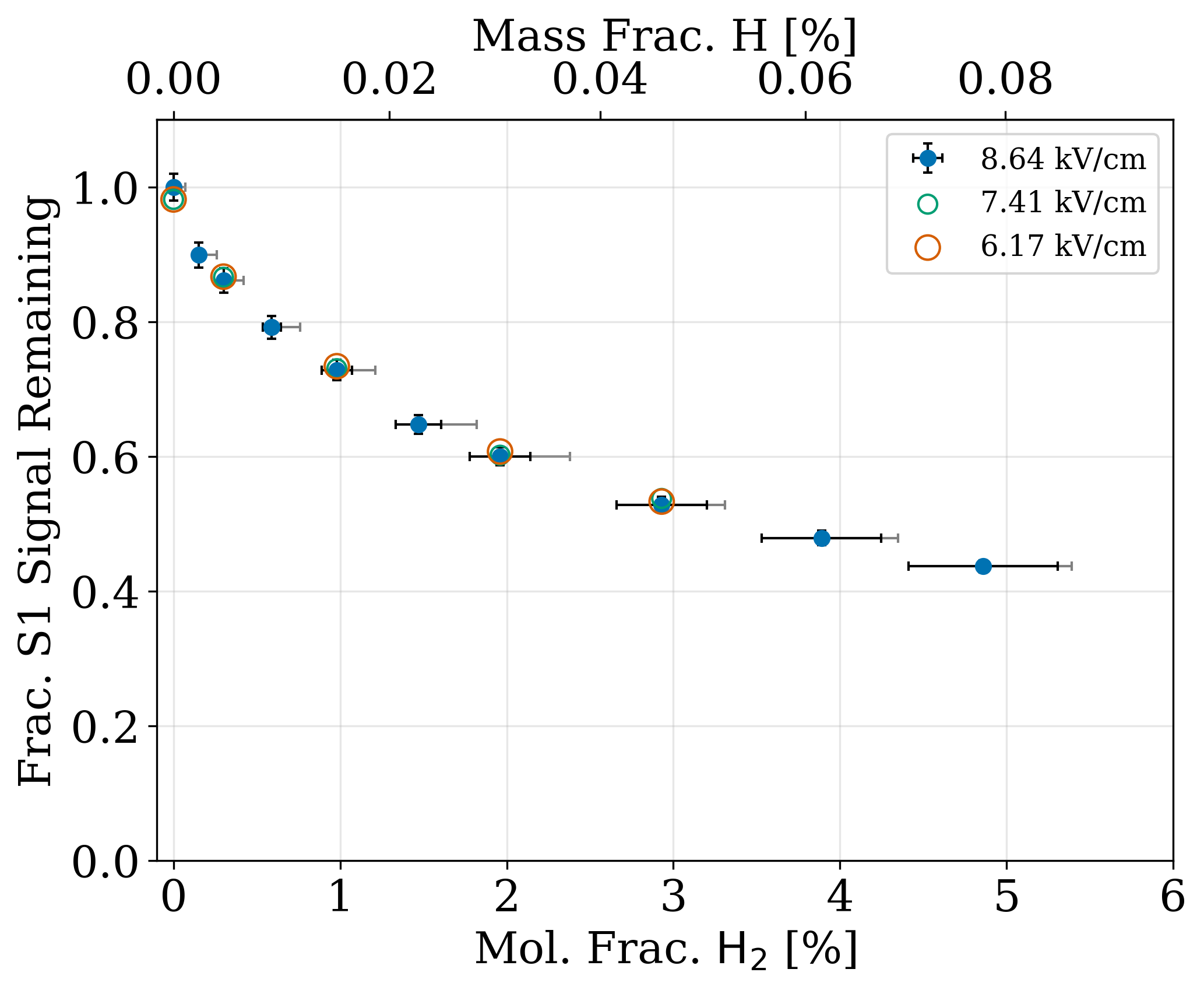}
\caption{Fraction of S1 signal remaining as a function of $\text{H}_2$ concentration at electroluminescence fields of 8.64 kV/cm (blue points), 7.41 kV/cm (green circles), and 6.17 kV/cm (orange circles). Vertical black error bars represent the combined mean response uncertainty described in Section \ref{sec:uncertainty_source}. Horizontal black error bars represent the uncertainty on the pressure/volume $\text{H}_2$ concentration measurement, while the single-sided gray error bars indicate the distance to the BGA value after each injection. S1 sizes are equivalent within uncertainties at all three field configurations, as expected.}
\label{fig:s1-h2}
\end{figure}

After the application of all selections and corrections detailed in Section~\ref{sec:analysis_methods}, we report measurements of the S1 and S2 signal reduction for $^{222}\text{Rn}$ alphas as a function of $\text{H}_2$ concentration in units of $\text{H}_2$ molar fraction and corresponding H mass fraction. Figure~\ref{fig:s1-h2} shows the fraction of the S1 signal remaining, with the blue points indicating measurements taken at the nominal electroluminescence field of 8.64 kV/cm. Vertical black error bars represent the combined mean response uncertainty described in Section \ref{sec:uncertainty_source}. Horizontal black error bars represent the 9\% relative uncertainty on the pressure/volume $\text{H}_2$ concentration measurement, while the single-sided gray error bars indicate the distance to the BGA value after each injection. S1 sizes from reduced-field datasets, which are expected to be identical to the nominal field configuration at a given $\text{H}_2$ concentration, are depicted with green and orange circles; all points are consistent within their assigned uncertainties. The S1 signal is reduced by $27 \pm 2$\% ($56 \pm 1$\%) compared to the xenon-only dataset at 1\% (5\%) mole fraction $\text{H}_2$. This reduction is attributed to xenon excimer quenching as discussed in Section~\ref{sec:h2effect}.

\begin{figure}[h]
\centering
\includegraphics[width=0.7\linewidth]{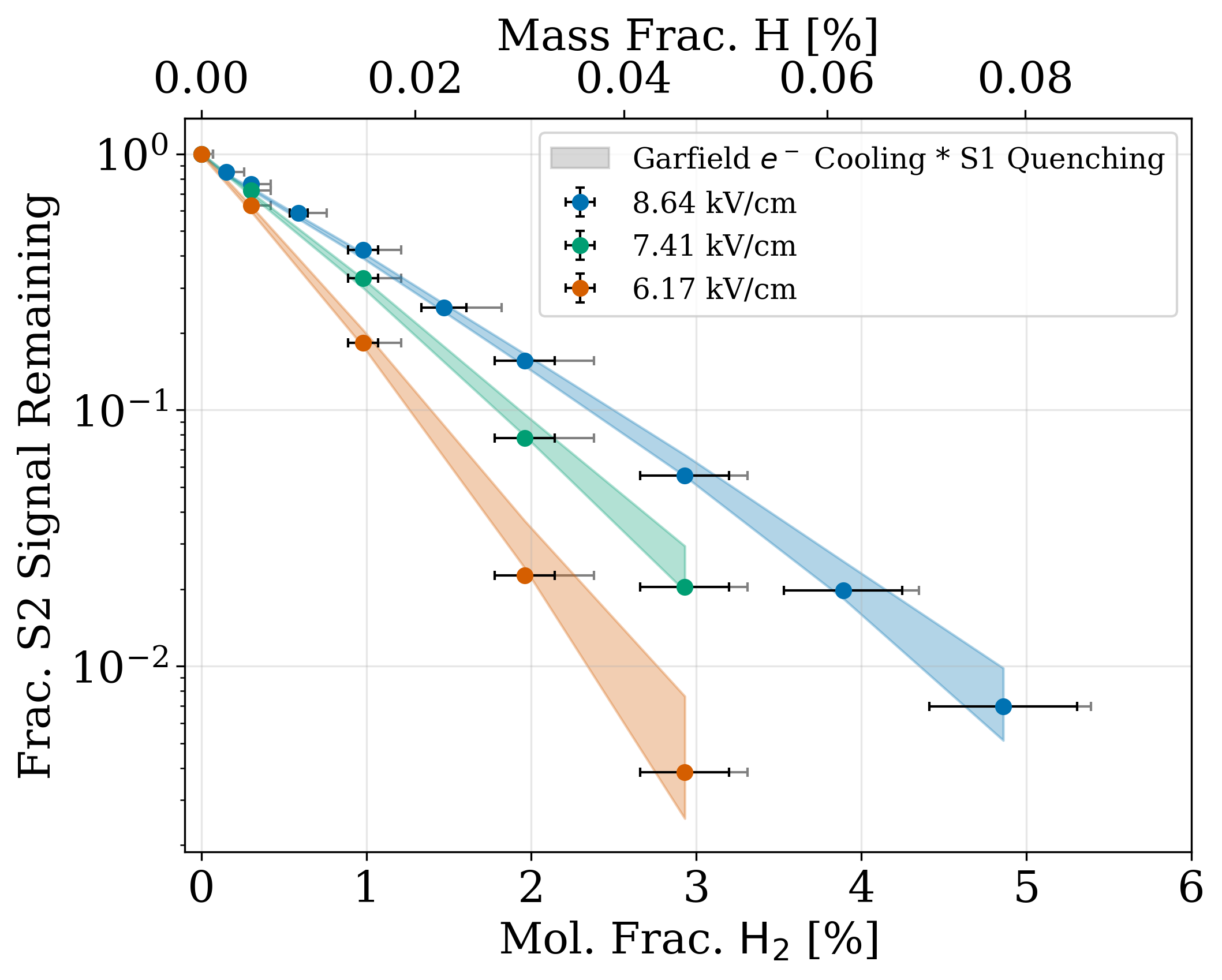}
\caption{Fraction of S2 signal remaining as a function of $\text{H}_2$ concentration at electroluminescence fields of 8.64 kV/cm (blue), 7.41 kV/cm (green), and 6.17 kV/cm (orange). Horizontal black error bars are identical to Figure~\ref{fig:s1-h2}; vertical black error bars represent the combined mean response uncertainty are drawn but not visible. The S2 size reduction is consistent with the combined effects of $e^-$ cooling and excimer quenching (shaded regions), predicted by Garfield++ and S1 data respectively, at all three field configurations.}
\label{fig:s2-h2}
\end{figure}

Figure~\ref{fig:s2-h2} shows the fraction of S2 signal remaining at electroluminescence fields of 8.64, 7.41, and 6.17 kV/cm. Horizontal error bars are identical to Figure~\ref{fig:s1-h2}; vertical errors are drawn but not visible due to the y-axis scale. At 1\% mole fraction $\text{H}_2$, the S2 signal is reduced by $58 \pm 1$\%, $67 \pm 1$\%, and $82 \pm 1$\% at the three field configurations compared to the respective xenon-only datasets. Data was collected in all three field configurations at 5\% mole fraction $\text{H}_2$, but only 8.64 kV/cm yielded S2s that could be reliably reconstructed and the others are therefore omitted from Figure~\ref{fig:s2-h2}. In the usable configuration, only $0.70 \pm 0.03$\% of the S2 signal remains. As discussed in Section~\ref{sec:h2effect}, the S2 signal is expected to be reduced by a combination of excimer quenching, which should be identical to that observed for S1s in gas, and electron cooling, which is well-modeled in Garfield++. The blue, green, and orange shaded regions represent the product of the electron cooling effect from the electroluminescence region simulations described in Section~\ref{sec:sim-extraction region} with the observed reduction in S1 size from Figure~\ref{fig:s1-h2}. This prediction is consistent with our data at all tested field configurations and $\text{H}_2$ concentrations, which indicates that we have accounted for the dominant mechanisms contributing to S2 signal reduction in gas. Additionally, our data confirms that the electron cooling effect is less pronounced at higher electroluminescence fields, which presents an opportunity to retain more signal at a given $\text{H}_2$ concentration.

We note that as discussed in Section~\ref{sec:monitor}, there was a 2.5\% increase in xenon density over the course of data collection. This increase is accounted for in our simulations by using the real detector pressure for each dataset, so the shaded regions in Figure~\ref{fig:s2-h2} can be directly compared to our measured values. However, the true S2 signal reduction at constant xenon density is slightly different than the values that we report. In pure xenon, this increase in xenon density corresponds to a 2\% total reduction in S2 signal, accounting for both the number of electrons produced at the interaction site and the electroluminescence yield. Although the magnitude of this effect may be altered by the presence of $\text{H}_2$, we expect the trend to remain the same, so our reported measurements represent a lower bound on the fraction of the S2 signal remaining.

\subsection{\label{sec:s2_field}S2 dependence on reduced electric field}

\begin{figure}[h]
\centering
\includegraphics[width=0.7\linewidth]{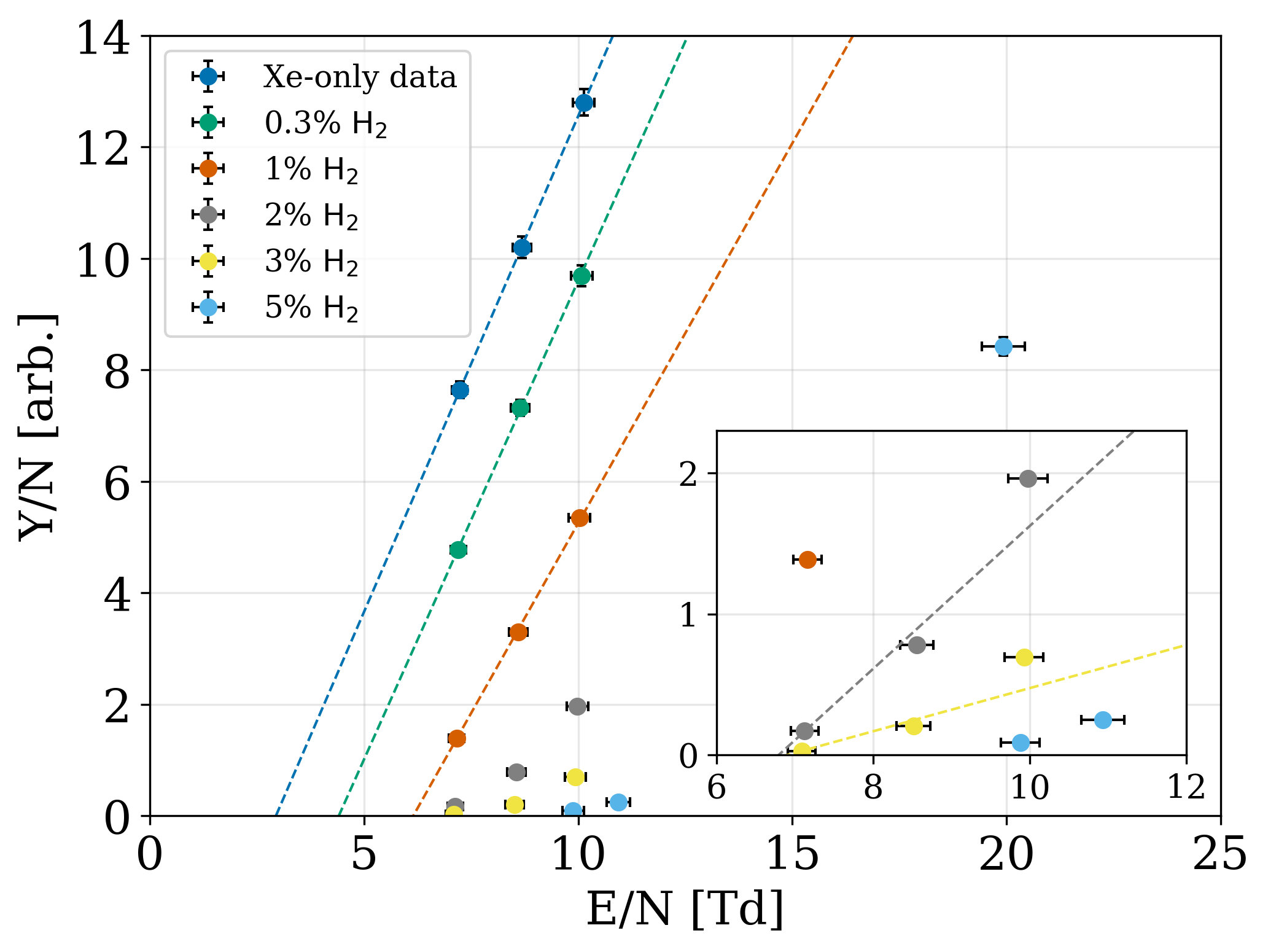}
\caption{Reduced S2 size as a function of reduced electric field at all target $\text{H}_2$ concentrations, including two additional datasets at 5\% mole fraction $\text{H}_2$ after partial recovery. Xenon-only points are well-described by a linear function, and predict a scintillation threshold consistent with previous measurements. An increased scintillation threshold is observed for higher $\text{H}_2$ concentrations, as well as non-linearity in the near-threshold response.}
\label{fig:s2-efield}
\end{figure}

We further explore the impact of $\text{H}_2$ on the relationship between electroluminescence field and S2 size. In the xenon-only case, the reduced electroluminescence yield Y/N [$\gamma$ $(e^-)^{-1}$ $\text{cm}^2$ $\text{atom}^{-1}$] has been shown to be roughly proportional to the reduced electric field E/N, which is typically expressed in units of Td [$10^{-17}$ V $\text{cm}^2$ $\text{atom}^{-1}$]~\cite{Monteiro_2007}. Accounting for variable xenon number density N, we plot relative S2 sizes for all anode configurations and $\text{H}_2$ concentrations as a function of the reduced field in Figure~\ref{fig:s2-efield}. In the xenon-only case (blue points), we recover the expected linear relationship with a scintillation threshold (x-intercept) at approximately 3 Td, which is comparable to previous measurements~\cite{Monteiro_2007, osti_3229491}. The scintillation threshold increases at higher $\text{H}_2$ concentration, which we attribute to electron cooling. We also observe non-linearity in the near-threshold S2 response at $\text{H}_2$ concentrations above 1\% mole fraction, which is highlighted in the plot inset. This effect is seen most clearly at 5\% mole fraction $\text{H}_2$, which includes two additional datasets taken at significantly lower number density (higher E/N) following partial recovery as detailed in Section~\ref{sec:datasets}. We note that non-linearity near the scintillation threshold has also been observed by a previous measurement in pure xenon~\cite{osti_3229491}. Determining the extent to which this effect is amplified by the presence of $\text{H}_2$ in the electroluminescence region would require additional xenon-only near-threshold measurements.

\subsection{\label{sec:drift_velocity}Electron drift velocity}

While the primary focus of our measurements is the impact of H$_2$ doping on the S2 signal size, assessing the sensitivity of a future HydroX experiment also relies on knowledge of additional detector parameters. In particular, the electron drift velocity determines the maximum drift time for a given detector and therefore the susceptibility window over which accidental S1-S2 coincidences can occur~\cite{acc_LZ}. Such coincidences constitute a background known to have significant impact in low energy recoil searches~\cite{LZ:2025igz, XENONnT_B8, PandaX_B8}. 

The electron drift velocity is computed using the drift time distribution of $^{218}\text{Po}$ and $^{214}\text{Po}$ alpha decays from the PMT screening mesh, which is shown in the left panel of Figure~\ref{fig:Rn222_cuts}. As discussed in Section~\ref{sec:event_sel}, the minimum S2 width at a given drift time corresponds to events with completely horizontal tracks. The intersection point of the minimum width contour and the screening mesh line therefore represents the drift time of horizontal alpha decays from the screening mesh. To account for the width of these alpha tracks, we add half the minimum S2 width at the screening mesh drift time, which gives the true drift time for an electron in the middle of the track to travel from the screening mesh to the gate, indicated with a red star. We divide the distance between the screening mesh and gate grid, 3.7 cm, by this drift time to determine the electron drift velocity, reported in units of mm\,/$\mu$s. The drift velocity uncertainty is taken to be the combined fit error from the intersection point and the minimum S2 width, and is less than 1\% for all datasets. We note the possibility of a small additional uncertainty in the electron drift distance due to imprecision in the construction of the TPC or deflection of the screening mesh and gate grids from the applied fields. However, the TPC consists exclusively of machined parts and the grids were designed for sub-mm deflection at the full 1.5-m LZ scale~\cite{LINEHAN2022165955}, so we neglect this error here.

\begin{figure}[h]
\centering
\includegraphics[width=0.7\linewidth]{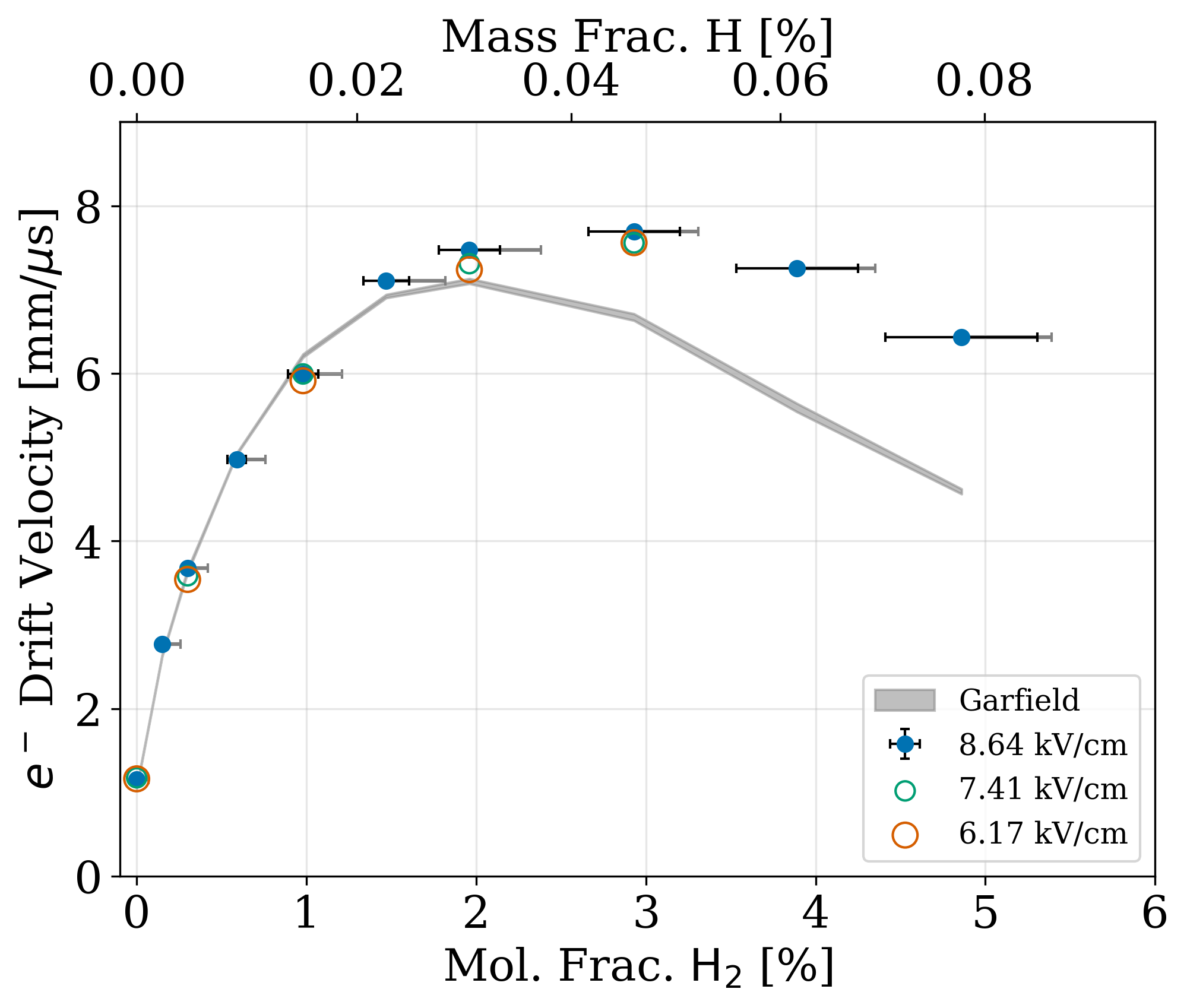}
\caption{Electron drift velocity as a function of $\text{H}_2$ concentration at electroluminescence fields of 8.64 kV/cm (blue points), 7.41 kV/cm (green circles), and 6.17 kV/cm (orange circles). Horizontal black error bars are identical to Figure~\ref{fig:s1-h2}. The grey band indicates the Garfield++ prediction, which is consistent with data up to 1\% mole fraction $\text{H}_2$ but diverges at higher concentrations.}
\label{fig:drift_vel}
\end{figure}

Figure~\ref{fig:drift_vel} shows the computed electron drift velocities at the three different electroluminescence fields. Notably, drift velocities in the reduced-field datasets are lower than nominal by up to 3\%, which may indicate slight field leakage from the electroluminescence region into the drift region. The data points match well with Garfield++ simulations up to 1\% mole fraction $\text{H}_2$, then gradually diverge at higher concentrations, with a measured value 40\% higher than simulation at 5\% mole fraction. Despite this discrepancy, a similar qualitative trend is observed between simulation and data, with electron drift velocity increasing rapidly, peaking, then falling again at increasing $\text{H}_2$ concentration. In pure xenon gas, the presence of other impurities, including $\text{N}_2$, $\text{O}_2$, and $\text{H}_2 \text{O}$, is observed to increase the maximum drift velocity. To evaluate whether xenon contamination accumulated during data collection could account for the disagreement between data and simulation, we performed additional simulations using a three-gas mixture with $\text{H}_2$ fixed at 5\% mole fraction. In all cases, the simulated electron drift velocity decreased with new contaminants, which is inconsistent with our measurement. More details about these simulations are included in Appendix~\ref{app:contamination}.

\subsection{\label{sec:diffusion}Diffusion measurements}

As electrons drift from the interaction site to the electroluminescence region, they undergo repeated collisions with the medium, leading to diffusion of the drifting electron cloud. Since the motion of the scattered electrons is stochastic, the diffusion effect can be effectively described as a Gaussian smearing of the charge spatial distribution. The diffusion is characterized by longitudinal and transverse components, corresponding to the directions parallel and perpendicular to the drift field, respectively.

The addition of H$_2$ to xenon is expected to affect both longitudinal and transverse diffusion coefficients. As discussed in Section~\ref{sec:h2effect}, the rotational and vibrational excitation modes of H$_2$ provide additional energy loss channels for drifting electrons. The resulting electron cooling reduces the mean kinetic energy of electrons, tending to suppress diffusion~\cite{Rolandi:2008ujz, NEXT:2018qyk}. However, H$_2$ doping also modifies the electron scattering cross sections and energy distribution, affecting the frequency of electron collisions and the mean free path between collisions. These changes affect both electron drift velocity and diffusion~\cite{Rolandi:2008ujz}. The interplay between these effects can lead to a complex dependence of the diffusion coefficients on H$_2$ concentration. 

Characterizing the impact of H$_2$ doping on electron diffusion is important for a future HydroX experiment, particularly for low threshold ``S2 only'' analyses. In such analyses, with the absence of a detectable S1, the conventional determination of the vertical interaction position from the S1-S2 time difference is no longer possible. The dependence of the S2 width on drift distance due to longitudinal diffusion provides an alternative method to estimate the vertical interaction position, partially recovering the vertical fiducialization capability for suppressing backgrounds originating near the detector boundaries. Similarly, transverse diffusion affects the $xy$ position resolution, which is also an input to the sensitivity model.

In this analysis, we focus on the longitudinal diffusion coefficient, $D_L$. Longitudinal diffusion affects the arrival time distribution of ionization electrons at the electroluminescence region. As a result, the measured S2 waveform can span a wider range in time, which can affect S2 pulse shape related quantities used in event reconstruction and signal-background discrimination. In contrast, transverse diffusion primarily affects the spatial distribution of the charge cloud at the gate, which cannot be effectively measured with this setup. The extraction of $D_L$ is complicated by the dependence of the S2 width on the orientation of the $^{222}\text{Rn}$ alpha tracks. The projection of the alpha track along the drift direction introduces an additional contribution to the S2 width beyond that from longitudinal diffusion.
To suppress this effect, the diffusion analysis selects events with approximately horizontal alpha tracks, corresponding to nearly uniform drift times along the track.

This selection utilizes the non-uniformity of the alpha energy deposition along the track. The stopping power increases toward the end of the alpha trajectory, producing an asymmetric ionization-density profile. For tracks with a vertical component, this ionization asymmetry is mapped into the asymmetry in S2 waveform. 
If the track has the direction opposite to the drift direction, the S2 area is weighted toward the left side of the pulse; if it aligns the drift direction, then the S2 area is weighted toward the right side.
We therefore use the S2 waveform skewness as a topology-based variable to select events with horizontal tracks. The skewness parameter is defined as
\begin{equation}
    \text{skewness} = \frac{(\text{AFT}95-\text{AFT}50)-(\text{AFT}50-\text{AFT}5)}{(\text{AFT}95-\text{AFT}50)+(\text{AFT}50-\text{AFT}5)}
\end{equation}
A symmetric waveform has skewness equal to 0. 

\begin{figure}
\centering
\includegraphics[width=.40\textwidth]{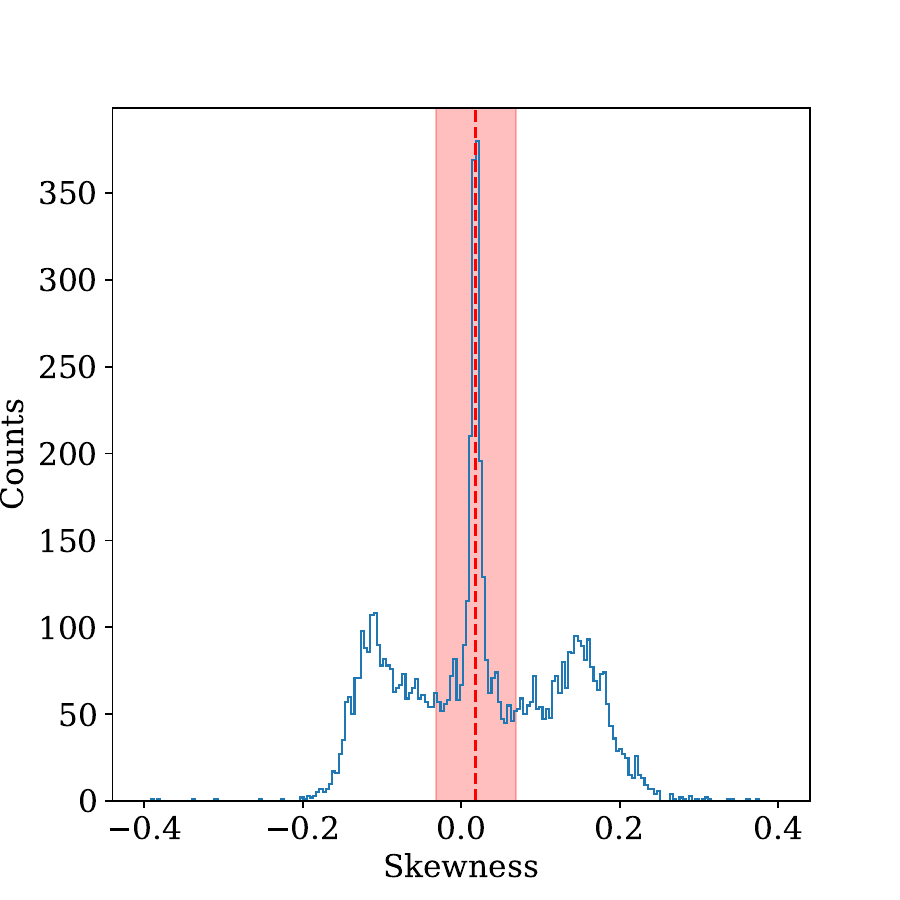}
\quad
\includegraphics[width=.55\textwidth]{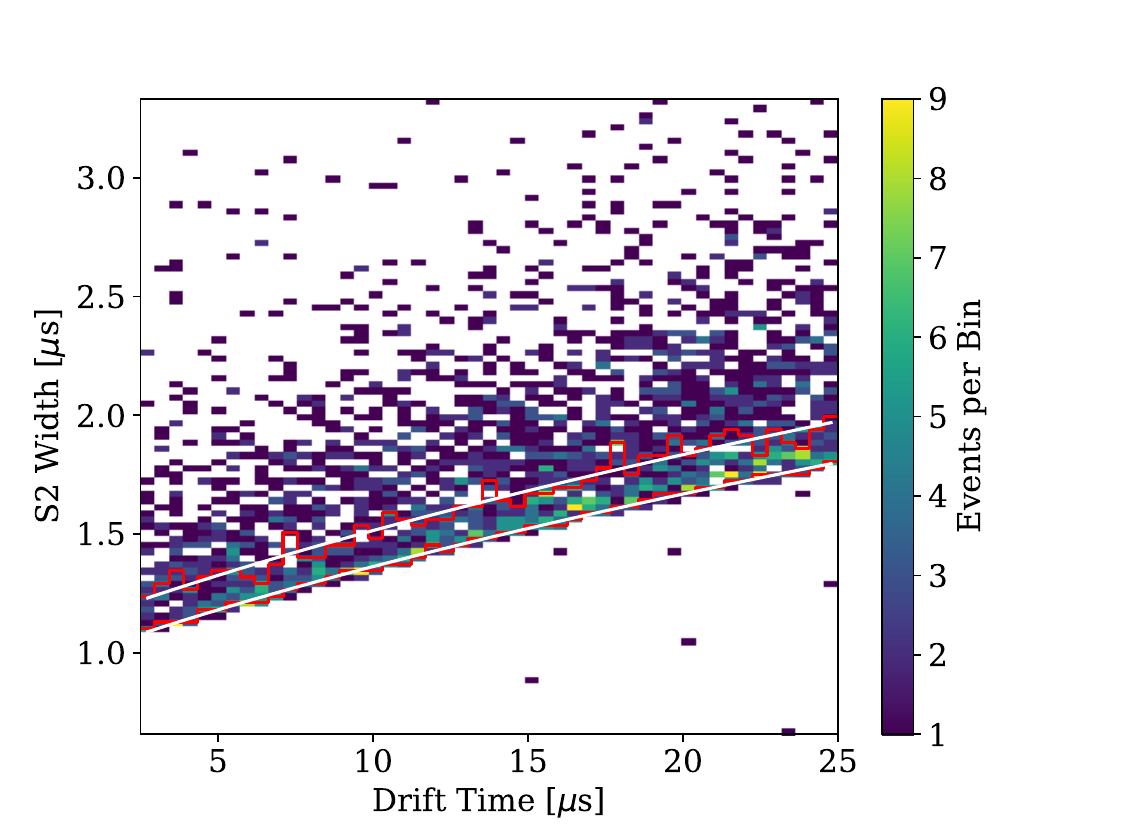}
\caption{Event selection for the measurement of the longitudinal diffusion coefficient. Left: S2 waveform skewness distribution, with the shaded region indicating the selection. Right: S2 width versus drift time after the skewness cut. The red lines indicate the lower and upper boundaries corresponding to 5$\%$ and 40$\%$ of the cumulative counts in each drift time bin, respectively. The white curves show fits to these boundaries, defining the final event selection.
\label{Fig: Skewness Cuts}}
\end{figure}

The skewness distribution for the xenon-only measurement is shown in Figure~\ref{Fig: Skewness Cuts}. The distribution is not centered exactly at zero, but is slightly shifted to positive values, indicating that the measured S2 waveforms have a small intrinsic asymmetry from detector effects such as field non-uniformity near the grid wires. Therefore, instead of selecting events around zero skewness, the median of the measured skewness distribution is used as the center of the selection. Events are selected within $\pm 0.05$ of the median. This requirement is chosen to preferentially select approximately horizontal alpha tracks while retaining sufficient statistics for the diffusion measurement. 

After applying the skewness cut, the selected events are examined in the space of S2 width versus drift time, as shown in Figure~\ref{Fig: Skewness Cuts}. Among the various contributions to the measured S2 width, longitudinal diffusion is expected to have the strongest dependence on drift time. Other effects are absorbed primarily into the intrinsic S2 electron cloud width, and are expected to remain approximately constant with $z$. As shown in Figure~\ref{Fig: Skewness Cuts}, the distribution after the skewness cut remains relatively broad, indicating that the skewness cut does not fully remove events with non-horizontal tracks. To further isolate the population with a clearer $z$-dependence on S2 width, an additional cut is applied in the S2 width versus drift time space. In each drift time bin, the S2 width distribution after skewness cut is used to define a lower boundary at the point where the cumulative counts reach $5\%$ of the total counts and an upper boundary at the point where the cumulative counts reach $40\%$. These boundaries select the high-statistics band used for the diffusion extraction. The lower and upper boundary points obtained from each bin are then fitted with the S2 width diffusion model, as detailed below, to obtain smooth cut curves as a function of drift time, as shown in Figure~\ref{Fig: Skewness Cuts}.

Assuming that the initial electron cloud has a uniform ellipsoidal charge distribution, the propagation of the distribution in a uniform electric field, including the effect of Coulomb repulsion between electrons, can be described as~\cite{Njoya:2019ldm,jacquet-thesis}:

\begin{equation}
    \frac{d\omega_{||}}{dt} = \beta E_{||}+\frac{2D_L}{\omega_{||}}
\end{equation}
where $\omega_{||}$ denotes the longitudinal radius of the electron cloud, $t$ is the time since interaction, $D_L$ is the longitudinal diffusion constant, $E_{||}$ is the longitudinal component of the electric field arising from Coulomb repulsion, and $\beta$ represents the local slope of the electron drift velocity as a function of electric field at the drift field. For the conditions considered in this work, the contribution from Coulomb repulsion is 
estimated to be below 1 V/cm, much smaller than the drift field. Its contribution to the longitudinal broadening is therefore
expected to be negligibly small compared with that from longitudinal diffusion and is not treated separately in the analysis. The measured broadening nevertheless effectively incorporates both effects and is expressed as
\begin{equation}
    \omega_{||} = \sqrt{4D_Lt+\omega^2_0}
\end{equation}
where $\omega_0$ represents the initial longitudinal width of the electron cloud and other contributions from detector response effects that are not expected to vary significantly with drift time. S2 width, defined as AFT90 $-$ AFT10, is converted to the equivalent Gaussian standard deviation by dividing by a factor of 2.563, determined from the corresponding Gaussian quantiles.
Converting the longitudinal component into the time domain,
by multiplying a factor of $1/(\sqrt{2}v_d)$~\cite{Njoya:2019ldm},
gives:
\begin{equation}
\label{eq:diffusion}
    \omega_{||} = \sqrt{\frac{2D_Lt}{v_d^2}+\omega^2_0}
\end{equation}
where $v_d$ is the electron drift velocity, determined directly from the data as described above.

\begin{figure}[h]
\centering
\includegraphics[width=0.7\linewidth]{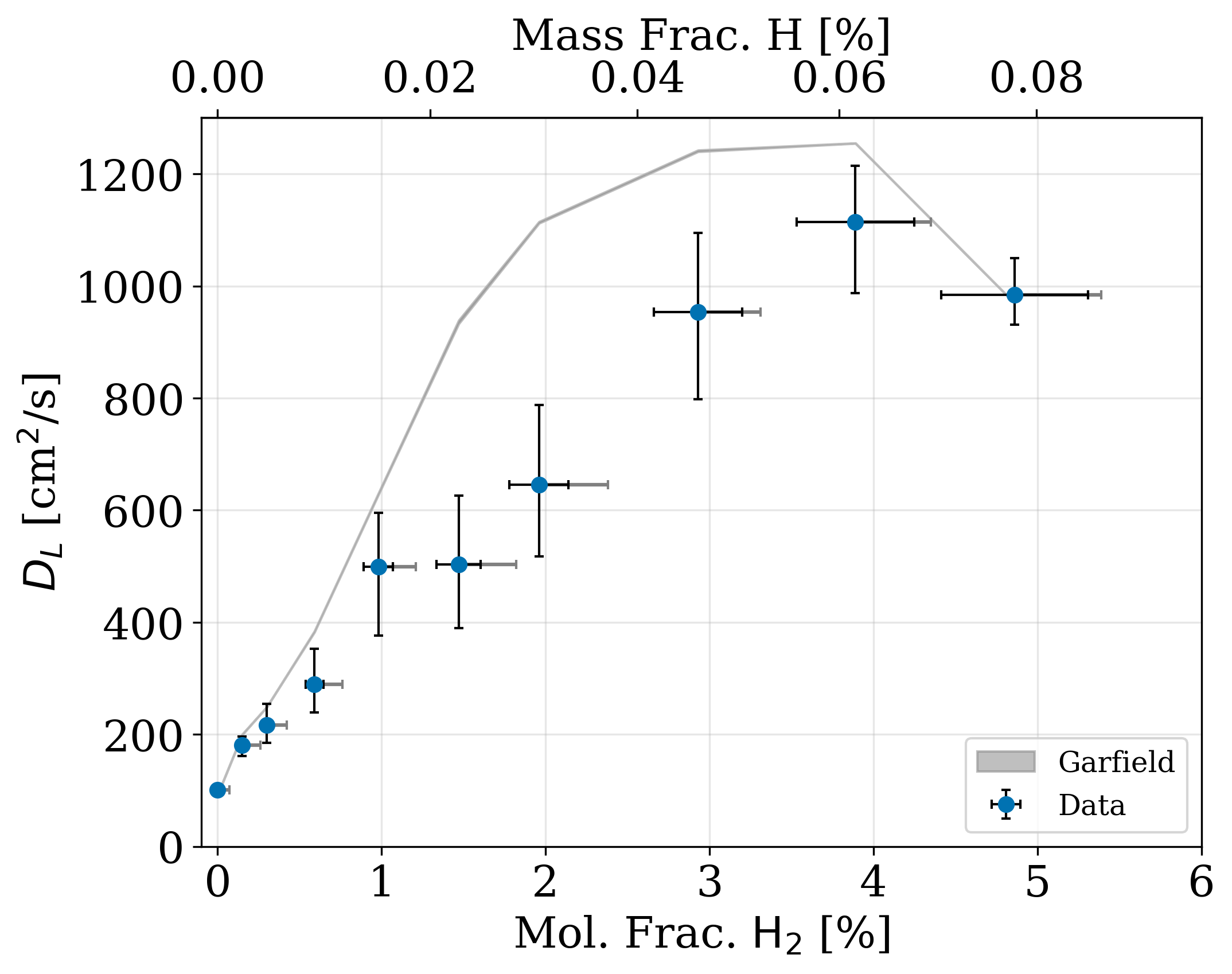}
\caption{Measured longitudinal diffusion coefficient as a function of H$_2$ concentration at electroluminescence fields of 8.64~kV/cm, compared with the Garfield++ prediction.}
\label{fig: diffusion result}
\end{figure}

Eq.~\ref{eq:diffusion} is fitted to the selected data after applying the two skewness and S2 width cuts. The longitudinal diffusion coefficients $D_L$ and the drift time independent term $\omega_0$ are extracted from the fit. The uncertainty on $D_L$ includes the uncertainties from the fit as well as that propagated from the measured drift velocity. In addition, the choice of S2 width definition can affect the extracted longitudinal diffusion coefficients due to deviations of the S2 waveforms from the assumed Gaussian shape in the presence of H$_2$. For consistency with the rest of the analysis, AFT90 $-$ AFT10 is used as the nominal S2 width definition. To assess the sensitivity of the extracted diffusion coefficients to this choice, two alternative width definitions, AFT85 $-$ AFT15 and AFT95 $-$ AFT5, are considered. The differences between the maximum and minimum values and the nominal result are taken as the upper and lower systematic uncertainties, respectively. These systematic uncertainties are incorporated into the total uncertainty on $D_L$ along with the contributions from the fit and the measured drift velocity. The resulting longitudinal diffusion coefficients at each H$_2$ concentration are summarized in Figure~\ref{fig: diffusion result}. 

For pure xenon, the measured longitudinal diffusion coefficient is consistent with the Garfield++ prediction. With increasing H$_2$ concentration, the discrepancy between the measurement and simulation increases, reaching the largest mismatch at a H$_2$ mole fraction of approximately 2$\%$. At higher H$_2$ concentrations, the discrepancy decreases, and the measurement and simulation coincide at approximately 5$\%$. The cause of this discrepancy is not fully understood and cannot be easily explained by gas contamination alone. Matching the simulated and measured diffusion coefficients would require a contamination level substantially higher than that expected in the detector. Also, contamination cannot fully explain the non-monotonic behavior of the discrepancy with the H$_2$ concentration. The extraction of longitudinal diffusion coefficient depends directly on the measured electron drift velocity, which exhibit discrepancies with respect to the Garfield++ predictions. Differences between the measured and simulated diffusion coefficients are therefore not unexpected. Despite these differences in magnitude, the measured dependence of the longitudinal diffusion coefficient on the H$_2$ concentration follows the overall trend predicted by the Garfield++ simulation.

\section{\label{sec:concl}Conclusions} In this work, we have constructed and deployed a test stand to measure the effect of possible mechanisms of xenon scintillation signal loss from doping xenon with a light molecule such as $\text{H}_2$. We measure the effect of varying concentrations of $\text{H}_2$ up to approximately 5\% on signal production, as well as the effect on electron transport parameters including drift velocity and longitudinal diffusion, in a xenon-$\text{H}_2$ gas TPC. At 1\% $\text{H}_2$, we observe a significant reduction in both the S1 and S2 signals, with the reduction in S2 highly dependent on the electric field. We use Garfield++ simulations to estimate the electron cooling contribution and our measured S1 reduction as a proxy for xenon excimer quenching, and show that these combined effects are consistent with our measured S2 reduction. At 1\% $\text{H}_2$ concentration, the electron drift velocity and longitudinal diffusion coefficient are significantly elevated with respect to pure xenon. These transport parameters are compared to microscopic simulations using Garfield++, where good agreement is observed at lower $\text{H}_2$ concentrations but the measurements diverge from simulations at higher $\text{H}_2$ concentrations.  

The application of $\text{H}_2$ doping to the potential improvement in low mass dark matter sensitivity for liquid xenon TPCs relies on a measurement of the solubility of $\text{H}_2$ in liquid xenon, which will determine the fraction of $\text{H}_2$ in the xenon gas versus liquid bulk. Further studies of the impact of $\text{H}_2$ on S1s in the liquid phase should also be explored, as well as any loss in electron extraction efficiency from the liquid to the gas phase. Overall, this measurement represents an important step toward evaluating the viability of xenon-$\text{H}_2$ mixtures for particle detection.

\appendix
\section{\label{app:h2_permeation}$\text{H}_2$ permeation test}

$\text{H}_2$ is known to permeate through fused silica glass, which ultimately degrades the vacuum quality of PMTs used in large-scale xenon detectors and results in an increased afterpulsing rate. We present relevant equations describing idealized $\text{H}_2$ permeation through a PMT window, and experimentally verify the rate of increase in afterpulsing for a Hamamatsu R8520-406 PMT exposed to 1 bara $\text{H}_2$ gas at room temperature.

\subsection{\label{app:equations}Relevant permeation equations}

The PMT window can be modeled as a thin planar membrane with area $A$ [$\text{cm}^2$], thickness $l$ [cm], external $\text{H}_2$ concentration $C_1$ [$N_{H_2}$ $\text{cm}^{-3}$], and internal concentration $\ll C_1$. The quantity $Q$ [$N_{H_2}$] that has diffused through the membrane after time $t$ [s] is given by
\begin{equation} \label{eq:a1}
    \frac{Q(t)}{AC_1} = \frac{Dt}{l} - l\left[\frac{1}{6}+\frac{2}{\pi^2}\sum_{n = 1}^\infty\frac{(-1)^n}{n^2}e^{-Dn^2\pi^2t/l^2}\right]
\end{equation}
where $D$ [$\text{cm}^2$ $\text{s}^{-1}$] is the diffusion constant~\cite{diffusion-math}. As t $\rightarrow \infty$, this expression converges to 
\begin{equation} \label{eq:a2}
    Q(t) = \frac{AC_1D}{l}\left(t-\frac{l^2}{6D}\right)
\end{equation}
which gives a constant rate of diffusion after a time-lag $\tau = l^2/6D$. Diffusion proceeds at a constant rate when the $\text{H}_2$ concentration $C(x)$ inside the membrane is fixed, or at ``steady state''. $\tau$ can therefore be interpreted as a characteristic time for the system to reach steady state. 

Assuming $D$ is constant, $C_1$ is related to the external gas pressure $p_{ext}$ [Pa] via $C_1 = Sp_{ext}$, where $S$ [$N_{H_2}$ $\text{cm}^{-3}$ $\text{Pa}^{-1}$] is the solubility constant for $\text{H}_2$ in silica glass. Using this relation and assuming the time lag is small, $Q$ can be expressed as 
\begin{equation} \label{eq:a3}
    Q(t) = \frac{KAp_{ext}t}{l}
\end{equation}
where $K$ [$N_{H_2}$ $\text{cm}^{-1}$ $\text{s}^{-1}$ $\text{Pa}^{-1}$] is the permeation constant defined as $K = DS$. In practice, $K$ is often chosen as the constant to report instead of $D$ because it is computed from geometric factors, $p_{ext}$, and $Q$, which are all directly measurable. By convention (and henceforth in this text), $K$ is expressed in units of ($\text{cm}^3 \text{ at NTP}$) $\text{s}^{-1}$ $\text{cm}^{-2}$ mm $\text{cmHg}^{-1}$, where ($\text{cm}^3 \text{ at NTP}$) is the number of $\text{H}_2$ molecules required to fill a 1 $\text{cm}^3$ volume at normal temperature and pressure, and s, $\text{cm}^2$, mm, and cmHg correspond to $t$, $A$, $l$, and $p_{ext}$, respectively. $K$ is assumed to be of the form 
\begin{equation} \label{eq:a4}
    K(T) \propto T^ne^{-\Delta H/RT}
\end{equation}
where $T$ is temperature, R is the ideal gas constant, $\Delta H$ is the activation enthalpy for diffusion, and $n$ is some constant. Taking $n = 0$ recovers the Arrhenius equation, but $n = 1$ has been shown to provide the best agreement with helium permeation data across a wide range of temperatures~\cite{shelby-chapter1}. 

\subsection{\label{app:design_results}Experimental design and results}

Experimental verification of the time to significant afterpulsing was performed in a separate SS vessel connected to the $\text{H}_2$ feed line as described in section \ref{sec:gas}. A Hamamatsu R8520-406 PMT was installed inside the vessel, which was filled with 1 bara of pure $\text{H}_2$ gas. The quantity of interest is the afterpulsing fraction $P(t)$, defined as the probability for a single electron to produce an afterpulse due to $\text{H}_2$ ionization while transiting the PMT after exposure time $t$. For $P\ll 1$, $P \propto Q$, and thus $P(t)$ follows the same functional form as $Q(t)$ (Eq.~\ref{eq:a1}) in the regime of interest up to a scaling constant. This constant is defined as the number of $\text{H}_2$ molecules that must enter the PMT vacuum to increase the rate of afterpulsing by 1\%, which is a function of the PMT geometry and integrated $e^{-}$--$\text{H}_2$ ionization cross-section from the photocathode to the first dynode.

At visible wavelengths, each photon liberates a single electron from the PMT photocathode~\cite{Faham_2015}. To expose the PMT to single photons, a blue LED inside the vessel was flashed at a rate of 50 Hz, with each flash lasting 100 ns. The LED voltage was tuned so that the number of photons detected by the PMT during each flash followed a Poisson distribution; 98\% of flashes had either 0 or 1 photons detected. The PMT response was digitized at 100 MHz for a period of 4.5 $\mu$s following each flash using a Digilent Analog Discovery 2 oscilloscope to capture any afterpulses originating from the initial liberated electrons~\cite{Antochi-2021}. A threshold-based pulse finding algorithm was implemented to determine the number of afterpulses following each detected photon. The distribution of the observed number of afterpulses was adjusted to account for the PMT dark rate, events with multiple detected photons, and photon/afterpulse detection efficiencies.

\begin{figure}[h]
\centering
\includegraphics[width=0.7\linewidth]{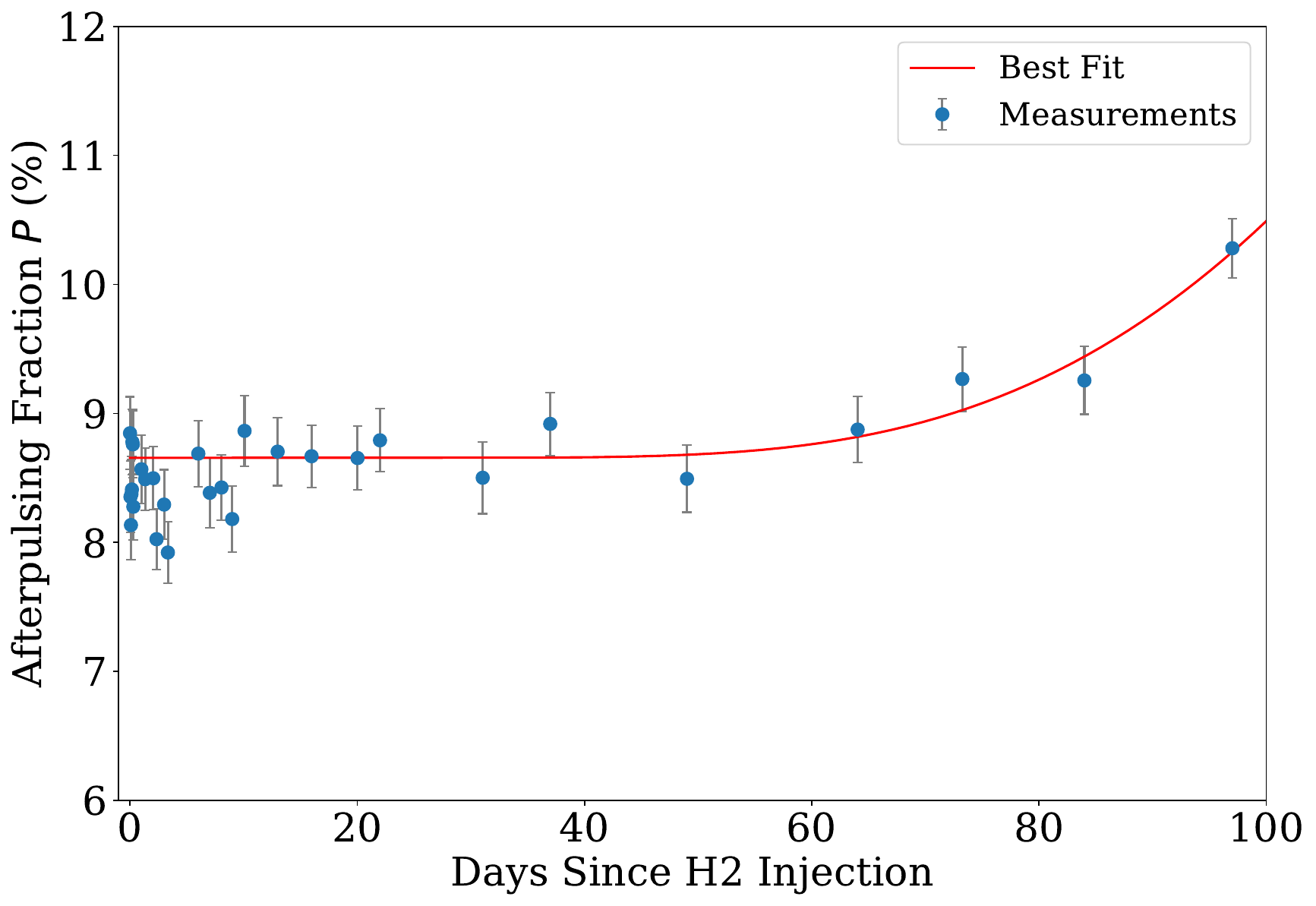}
\caption{Afterpulsing fraction $P$ as a function of time for a Hamamatsu R8520-406 PMT exposed to 1 bara of $\text{H}_2$ gas at room temperature ($T = 293$ K). Measurements are fit to Eq.~\ref{eq:a1} (red line) to extract the permeation constant $K$ for $\text{H}_2$ through fused silica.}
\label{fig:h2-ap-test}
\end{figure}

Prior to $\text{H}_2$ injection, $P$ was calculated to be $8.4 \pm 0.2$\%. This value is significantly higher than $P$ for other R8520-406 PMTs tested ($\sim$2\%), which may indicate enhanced permeation for this specific PMT due to a leak developed during previous thermal cycling~\cite{Antochi-2021}. The PMT remained in the vessel for 100 days, with $P$ re-assessed periodically during this time. The results of these measurements are summarized in Fig~\ref{fig:h2-ap-test}; the final value for $P$ was $10.3 \pm 0.2$\%, with most of the increase in afterpulsing observed over the last 30 days. The data were fit to Eq.~\ref{eq:a1}, with $C_1$ and $l$ allowed to vary and $D$ fixed at $7.9 \times 10^{-12}\text{ cm}^2$ $\text{s}^{-1}$~\cite{SHANG20095435}. An additional y-offset parameter $k$ was included to account for the initial value of $P$ prior to $\text{H}_2$ exposure, and the resulting best-fit line is shown in Fig~\ref{fig:h2-ap-test}.

Based on its relation to $\tau$, $l$ should be well-constrained by the time at which the first increase in afterpulsing is observed. The best-fit value for $l$ is $0.30 \pm 0.03$ mm, which indicates a PMT window four times thinner than specified by Hamamatsu. We interpret this value as an effective window thickness $l_{\textit{eff}}$, which encompasses non-ideal behavior in real $\text{H}_2$ permeation. These effects may include diffusion through the edge of the window, where the path to the internal vacuum is shorter, as well as a PMT-specific leak as discussed above. Conversely, $K$, which is proportional to $C_1$, is poorly-constrained by these measurements since the test concluded before steady state permeation was achieved. The best-fit asymptotic rate of increase in the afterpulsing fraction $\frac{dP}{dt}\bigr\rvert_{t\rightarrow \infty}$ is $0.55 \pm 0.41$\% per day, which corresponds to $K = 7.2 \pm 5.5 \times 10^{-13}$ ($\text{cm}^3 \text{ at NTP}$) $\text{s}^{-1}$ $\text{cm}^{-2}$ mm $\text{cmHg}^{-1}$ after applying the scaling constant. This is consistent with the prediction of $K = 2.8^{+1.2}_{-0.8} \times 10^{-13}$ from historical measurements~\cite{altemose-1961, norton-1957, lee-1963, williams-1922}, depicted in Figure~\ref{fig:h2_results}. $K$ and $D$ are predicted to be reduced by factors of $10^3$ and $10^5$, respectively, at the operating temperature of large-scale xenon detectors ($T = 178$ K). This means that $\text{H}_2$ ingress is not a risk for these experiments, which can tolerate few-percent level increases in $P$ before PMT functionality is compromised.

\section{\label{app:contamination}Effect of potential xenon contaminants}

\subsection{Dedicated measurements}\label{xe-cont} A separate xenon-only data-taking campaign was performed to investigate the potential effect of contamination on our measured signal sizes and electron drift velocities. A small but noticeable increase in the electron drift velocity of $^{222}$Rn alpha events was observed when the xenon was not actively purified. This behavior is consistent with the presence of contaminants in the gas, such as nitrogen or other cooling gases, which can influence the electron drift velocity. The measured drift velocity is therefore used as an indicator of changes in the contamination level over time.

\begin{figure}
    \centering
    \includegraphics[width=0.7\linewidth]{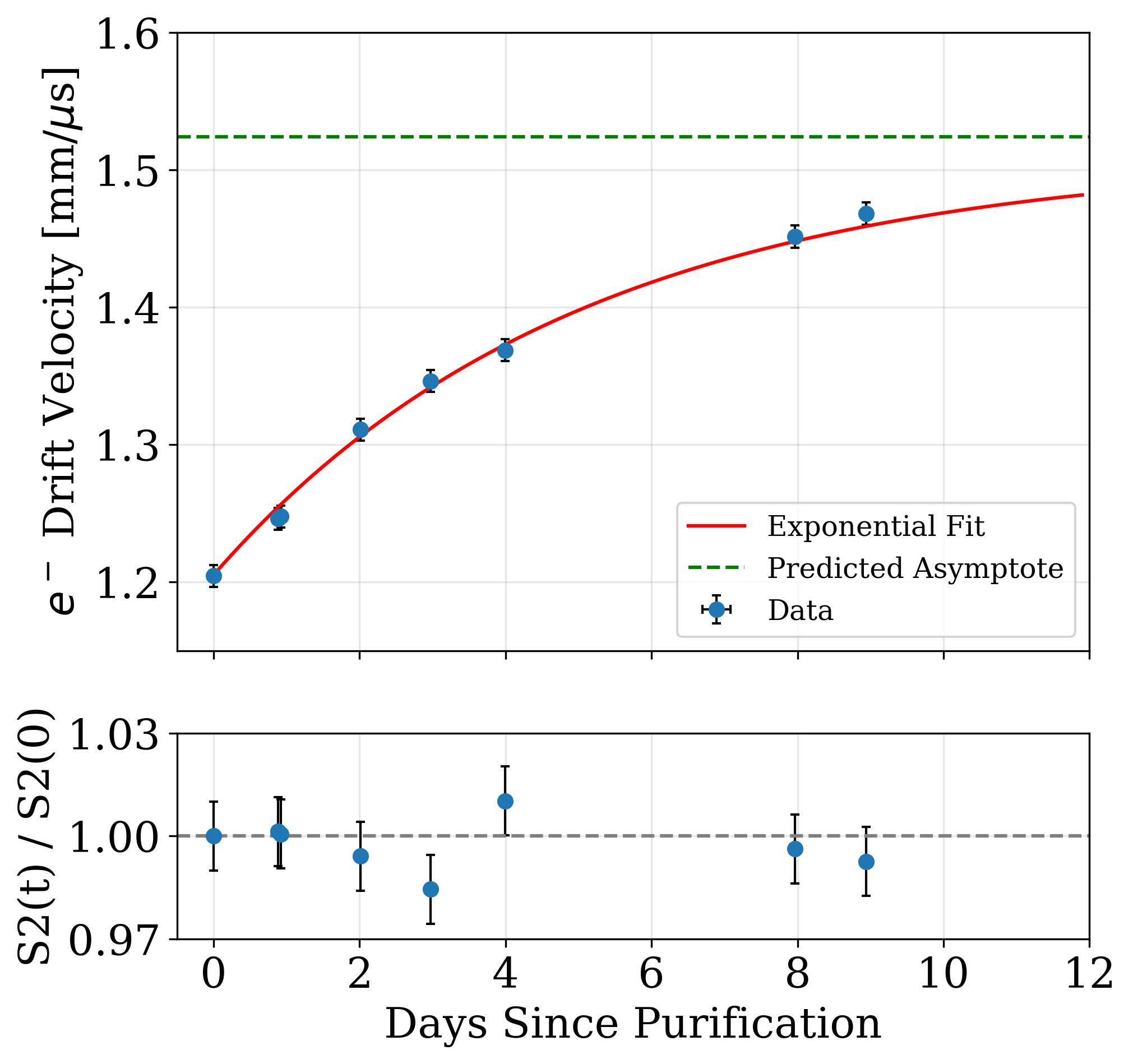}
    \caption{Electron drift velocity (top) and relative S2 signal size (bottom) as a function of time since xenon purification. The drift velocity is fitted with an exponential function approaching a plateau. The S2 signal size is shown as the ratio to the measurement immediately after purification.}
    \label{fig:Run3 contamination}
\end{figure}

Measurements were taken over several days without active purification to allow contaminants to accumulate and evaluate their potential impact on the S2 signal size under the highest contamination levels. 
The evolution of the electron drift velocity during this period is shown in the upper panel of Figure~\ref{fig:Run3 contamination} as a function of the number of days since the xenon was last purified through the zirconium getter. The drift velocity increased over time and approached a plateau, consistent with the gradual accumulation of contaminants from outgassing of wetted materials in the system. 
The plateau suggests that the contamination level had approached its maximum under these conditions. 
Assuming nitrogen as the dominant contaminant, the observed increase in drift velocity corresponds to an estimated maximum N$_2$ concentration of approximately 60~ppm. For other potential contaminants, such as hydrogen or oxygen, the concentrations required to produce the same increase would be lower. 
Despite the accumulated contamination, no significant change in the S2 signal size was observed over the same period, as shown in the lower panel of Figure~\ref{fig:Run3 contamination}. Therefore, we expect the impact of this contaminant on our signal size measurements to be negligible. 

\subsection{Simulations} As discussed in Sec.~\ref{sec:drift_velocity} and Sec.~\ref{sec:diffusion}, differences are observed between the measured and Garfield++ predicted electron drift velocities and longitudinal diffusion coefficients at elevated $\text{H}_2$ concentrations. Given the observed change in electron drift velocity discussed in Appendix~\ref{xe-cont}, one possible origin of these differences is contamination during data taking. 

To investigate this possibility, the Garfield++ simulations were extended to include potential contaminants in the gas mixture. Since the measurements at different H$_2$ concentration were acquired sequentially over several days without purification, the data with the highest H$_2$ concentration is expected to have the largest accumulated contamination. Note that we acquired the xenon-only baseline dataset immediately after stopping purification, so we do not expect there to be any substantial effect from contamination. In addition, the difference between the measured and simulated drift velocities is largest at the highest H$_2$ concentration. We therefore use the measurement at an H$_2$ mole fraction of 4.86$\%$ to evaluate whether contamination could account for the observed differences, and if so, the contaminant concentration required to reproduce the measurements.

\begin{figure}[h]
\centering
\includegraphics[width=0.7\linewidth]{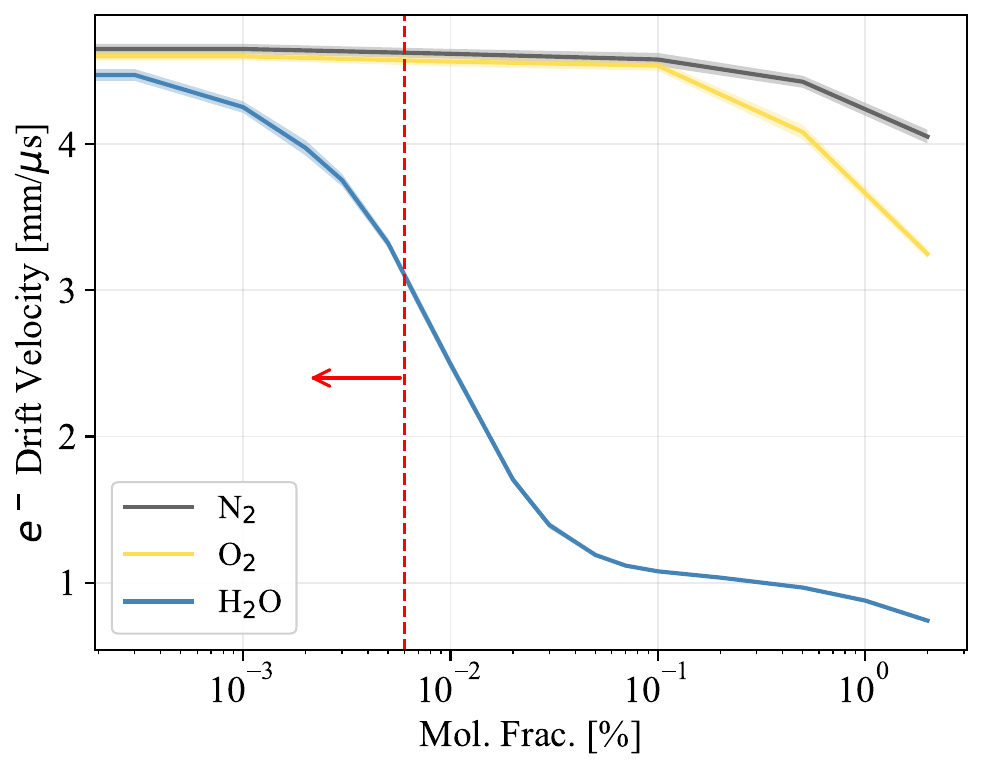}
\caption{Simulated electron drift velocity as a function of contaminant mole fraction for N$_2$, O$_2$, and H$_2$O, with the H$_2$ mole fraction fixed at 4.86$\%$ and electroluminescence field of 8.64 kV/cm. The shaded bands show the statistical uncertainty of the simulation. The dashed red line marks the maximum possible contamination level of 60 ppm, and the arrow indicates the allowed range.}
\label{fig: drift velocity with contamination sim}
\end{figure}

Three potential contaminants, N$_2$, O$_2$, and H$_2$O, are considered. For simplicity, each contaminant is introduced independently, such that each simulated gas mixture consists of xenon, H$_2$, and one contaminant species. The H$_2$ mole fraction is fixed at 4.86$\%$, while the contaminant concentration is varied and the xenon fraction is adjusted accordingly to maintain a total of 100$\%$. Figure~\ref{fig: drift velocity with contamination sim} shows the simulated electron drift velocity as a function of contaminant concentration. For all three species considered, increasing the contaminant concentration decreases the predicted drift velocity at this H$_2$ concentration. In contrast, the measured drift velocity is higher than the prediction for the nominal Xe-H$_2$ mixture. The addition of any of the considered contaminants therefore increases, rather than reduces, the differences between measurement and simulation at this H$_2$ level. Within the contaminants and concentrations considered here, gas contamination cannot account for the observed drift velocity discrepancy, and it is unlikely to fully explain the longitudinal diffusion coefficient difference. 
 
\begin{acknowledgments}
T. Biesiadzinski, A. Fan, T. Shutt, A. Wang and the construction of the test stand were supported by the Department of Energy, Laboratory Directed Research and Development program at SLAC National Accelerator Laboratory, under contract DE-AC02-76SF00515. R. Coronel acknowledges support from the Stanford Graduate Fellowship and the Stanford Physics Department Fellowship. A. Wang would like to acknowledge additional support from a Kavli Institute for Particle Astrophysics and Cosmology (KIPAC) fellowship. 

The authors are grateful to Jonas Muhlenkamp and Mirella Vassilev for their help with construction of the test stand. We would like to thank Mani Tripathi for providing us with the signal amplification boards in the DAQ chain. The authors would also like to thank Frank Wolfs, Hugh Lippincott, and Elisa Jacquet for useful discussions. 

\end{acknowledgments}

\bibliographystyle{JHEP}
\bibliography{ref}

@PREAMBLE{
 "\providecommand{\noopsort}[1]{}" 
 # "\providecommand{\singleletter}[1]{#1}%" 
}

@INPROCEEDINGS{Tezuka2004,
  author={Tezuka, C. and Hasebe, N. and Kobayashi, S. and Igarashi, T. and Mimura, M. and Hosojima, T. and Kobayashi, M.-N. and Doke, T. and Miyajima, M. and Miyach, T. and Okada, H. and Shibamura, E. and Pushkin, K.N. and Ulin, S.E.},
  booktitle={IEEE Symposium Conference Record Nuclear Science 2004.}, 
  title={Electron diffusion and scintillation in xenon doped with hydrogen for high-pressure xenon time projection chamber}, 
  year={2004},
  volume={2},
  number={},
  pages={1157-1159 Vol. 2},
  doi={10.1109/NSSMIC.2004.1462407}}

@article{KOBAYASHI2004327,
title = {Scintillation luminescence for high-pressure xenon gas},
journal = {Nuclear Instruments and Methods in Physics Research Section A: Accelerators, Spectrometers, Detectors and Associated Equipment},
volume = {531},
number = {1},
pages = {327-332},
year = {2004},
note = {Proceedings of the 5th International Workshop on Radiation Imaging Detectors},
issn = {0168-9002},
doi = {https://doi.org/10.1016/j.nima.2004.06.024},
url = {https://www.sciencedirect.com/science/article/pii/S0168900204011891},
author = {S. Kobayashi and N. Hasebe and T. Igarashi and M.-N. Kobayashi and T. Miyachi and M. Miyajima and H. Okada and O. Okudaira and C. Tezuka and E. Yokoyama and T. Doke and E. Shibamura and V.V. Dmitrenko and S.E. Ulin and K.F. Vlasik}
}

@article{lux_elx,
   title={{Data acquisition and readout system for the LUX dark matter experiment}},
   collaboration={LUX},
   volume={668},
   ISSN={0168-9002},
   url={http://dx.doi.org/10.1016/j.nima.2011.11.063},
   DOI={10.1016/j.nima.2011.11.063},
   journal={Nuclear Instruments and Methods in Physics Research Section A: Accelerators, Spectrometers, Detectors and Associated Equipment},
   publisher={Elsevier BV},
   author={Akerib, D.S. and Bai, X. and Bedikian, S. and Bernard, E. and Bernstein, A. and Bradley, A. and Cahn, S.B. and Carmona-Benitez, M.C. and Carr, D. and Chapman, J.J. and Clark, K. and Classen, T. and Coffey, T. and Curioni, A. and Dazeley, S. and de Viveiros, L. and Dragowsky, M. and Druszkiewicz, E. and Faham, C.H. and Fiorucci, S. and Gaitskell, R.J. and Gibson, K.R. and Hall, C. and Hanhardt, M. and Holbrook, B. and Ihm, M. and Jacobsen, R.G. and Kastens, L. and Kazkaz, K. and Lander, R. and Larsen, N. and Lee, C. and Leonard, D. and Lesko, K. and Lyashenko, A. and Malling, D.C. and Mannino, R. and McKinsey, D.N. and Mei, D. and Mock, J. and Morii, M. and Nelson, H. and Nikkel, J.A. and Pangilinan, M. and Phelps, P. and Shutt, T. and Skulski, W. and Sorensen, P. and Spaans, J. and Stiegler, T. and Svoboda, R. and Sweany, M. and Szydagis, M. and Thomson, J. and Tripathi, M. and Verbus, J.R. and Walsh, N. and Webb, R. and White, J.T. and Wlasenko, M. and Wolfs, F.L.H. and Woods, M. and Zhang, C.},
   year={2012},
   month=mar, pages={1–8} }

@software{strax,
  author       = {Jelle Aalbers and
                  Joran R. Angevaare and
                  Daniel Wenz and
                  Chris Tunnell and
                  Dacheng Xu and
                  pyup.io bot and
                  Yossi Mosbacher and
                  Peter Gaemers and
                  Darryl Masson and
                  Boris Bauermeister and
                  Daniel Coderre and
                  tianyu zhu and
                  Sid El Moctar AHMED MAOULOUD and
                  Erik Hogenbirk and
                  Aaron Higuera and
                  Lanqing Yuan and
                  Joe Howlett and
                  Sophia Farrell and
                  Melih Kara and
                  Alexander Bismark and
                  Carlo Fuselli and
                  Dominick Cichon and
                  Evan Shockley and
                  Jianyang Qi and
                  Shenyang Shi and
                  Shixiao Liang},
  title        = {AxFoundation/strax: v1.6.4},
  month        = may,
  year         = 2024,
  publisher    = {Zenodo},
  version      = {v1.6.4},
  doi          = {10.5281/zenodo.11355772},
  url          = {https://doi.org/10.5281/zenodo.11355772}
}

@PHDTHESIS{stifter-thesis,
   author = "K. Stifter",
   title = "The LZ Dark Matter Experiment:
From Detector Development to Early Data",
   school = "Stanford University",
   type = "{PhD} Dissertation",
   address = "Department of Physics",
   month = sep,
   year = 2021,
   note = "",
}

@PHDTHESIS{whitis-thesis,
   author = "T.J. Whitis",
   title = "Measurement of Time Projection Chamber Optical Properties and Xenon Circulation System Development for The LZ Experiment",
   school = "Case Western Reserve University",
   type = "{PhD} Dissertation",
   address = "Department of Physics",
   month = jan,
   year = 2019,
   note = "",
}

@PHDTHESIS{jacquet-thesis,
   author = "E. Jacquet",
   school = "Imperial College London",
   title = "Reconstruction of ionisation signals in LXe-TPCs: applications to neutrinoless double-beta decay searches in the LUX-ZEPLIN (LZ) experiment",
   url={https://spiral.imperial.ac.uk/handle/10044/1/149351},
   type = "{PhD} Dissertation",
   address = "Department of Physics",
   year = 2026,
   note = "",
}

@software{astar,
  author       = { M.J. Berger and J.S. Coursey and M.A. Zucker and J. Chang},
  title        = {{ESTAR, PSTAR, and ASTAR: Computer Programs for Calculating Stopping-Power and Range Tables for Electrons, Protons, and Helium Ions (version 1.2.3)}},
  year         = 2005,
  publisher    = {National Institute of Standards and Technology, Gaithersburg, MD.},
  version      = {v1.2.3},
  url          = {http://physics.nist.gov/Star}
}

@Misc{NIST_ASD,
author = {A.~Kramida and {Yu.~Ralchenko} and
J.~Reader and {and NIST ASD Team}},
HOWPUBLISHED = {{NIST Atomic Spectra Database
(ver. 5.11), [Online]. Available:
{\tt{https://physics.nist.gov/asd}} [2024, October 15].
National Institute of Standards and Technology,
Gaithersburg, MD.}},
year = {2023},
}

@incollection{NIST_ionization,
author = "Sharon G. Lias and Joel F. Liebman",
booktitle = {NIST Chemistry WebBook, NIST Standard Reference Database Number 69},
editor = "P.J. Linstrom and W.G. Mallard",
chapter = {Ion Energetics Data},
   publisher = "National Institute of Standards and Technology",
   address = "Gaithersburg MD, 20899",
   edition = "Second",
   month = "12~" # december,
   year = "2008",
doi= {https://doi.org/10.18434/T4D303},
urldate = {2024-10-15}
}

@article{h2-electron,
author = {Yoon, Jung-Sik and Song, Mi-Young and Han, Jeong-Min and Hwang, Sung and Chang, Won-Seok and Lee, Bongju and Itikawa, Yukikazu},
year = {2008},
month = {06},
pages = {913-931},
title = {Cross Sections for Electron Collisions with Hydrogen Molecules},
volume = {37},
journal = {Journal of Physical and Chemical Reference Data - J PHYS CHEM REF DATA},
doi = {10.1063/1.2838023}
}

@BOOK{shelby-chapter1,
   author = "James E. Shelby",
   title = "Handbook of Gas Diffusion in Solids and Melts",
   publisher = "ASM International",
   month = "1~",
   year = "1996",
}

@BOOK{diffusion-math,
   author = "J. Crank",
   title = "The Mathematics of Diffusion",
   publisher = "Oxford University Press",
   edition = "Second",
   year = "1975",
}

@article{norton-1957,
  title = {Permeation of Gases Through Solids},
  author = {Norton, Francis J.},
  journal = {J. Appl. Phys.},
  volume = {28},
  pages = {34},
  numpages = {6},
  year = {1957},
  month = {July},
  publisher = {AIP Publishing},
  doi = {https://doi.org/10.1063/1.1722570},
}

@article{lee-1963,
  title = {Diffusion of Hydrogen in Natural and Synthetic Fused Quartz},
  author = {Lee, R. W.},
  journal = {J. Chem. Phys.},
  volume = {38},
  pages = {448},
  numpages = {8},
  year = {1963},
  month = {January},
  publisher = {AIP Publishing},
  doi = {https://doi.org/10.1063/1.1733679},
}

@article{altemose-1961,
  title = {Helium Diffusion through Glass},
  author = {Altemose, V. O.},
  journal = {J. Appl. Phys.},
  volume = {32},
  pages = {1309},
  numpages = {8},
  year = {1961},
  month = {July},
  publisher = {AIP Publishing},
  doi = {https://doi.org/10.1063/1.1736226},
}

@article{williams-1922,
  title = {The Diffusion of Hydrogen and Helium Through Silica Glass and Other Glasses},
  author = {Williams, G. A. and Ferguson, J. B.},
  journal = {J. Am. Chem. Soc.},
  volume = {44},
  issue = {10},
  pages = {2160},
  numpages = {8},
  year = {1922},
  month = {October},
  publisher = {ACS Publications},
}

@techreport{et-report,
  author      = "Garrard, C. C. and McAlpine, R. M. and Wright, A. G.",
  title       = "The Effect of Exposure to Helium on Photomultiplier Performance and Lifetime",
  institution = "ET Enterprises",
  year        = "2012",
}

@article{lindhard,
title = {{Integral Equations Governing Radiation Effects. (Notes on atomic collisions, III)}},
author = {Lindhard, J and Nielsen, V and Scharff, M and Thomsen, P V},
url = {https://www.osti.gov/biblio/4701226}, 
journal = {Kgl. Danske Videnskab., Selskab. Mat. Fys. Medd.},
volume = {33},
number = {10},
year = {1963},
month = {1}
}

@article{HITACHI2005247,
title = {Properties of liquid xenon scintillation for dark matter searches},
journal = {Astroparticle Physics},
volume = {24},
number = {3},
pages = {247-256},
year = {2005},
issn = {0927-6505},
doi = {https://doi.org/10.1016/j.astropartphys.2005.07.002},
url = {https://www.sciencedirect.com/science/article/pii/S0927650505000964},
author = {Akira Hitachi}
}

@article{exciton-trapping,
    author = {Peterson, Eric S. and Schwartz, Benjamin J. and Harris, Charles B.},
    title = "{The dynamics of exciton tunneling and trapping in condensed xenon on ultrafast time scales}",
    journal = {The Journal of Chemical Physics},
    volume = {99},
    number = {3},
    pages = {1693-1702},
    year = {1993},
    month = {08},
    issn = {0021-9606},
    doi = {10.1063/1.465286},
    url = {https://doi.org/10.1063/1.465286},
    eprint = {https://pubs.aip.org/aip/jcp/article-pdf/99/3/1693/19042450/1693\_1\_online.pdf},
}

@article{rate-constants,
    author = {Velazco, J. E. and Kolts, J. H. and Setser, D. W.},
    title = "{Rate constants and quenching mechanisms for the metastable states of argon, krypton, and xenon}",
    journal = {The Journal of Chemical Physics},
    volume = {69},
    number = {10},
    pages = {4357-4373},
    year = {1978},
    month = {11},
    issn = {0021-9606},
    doi = {10.1063/1.436447},
    url = {https://doi.org/10.1063/1.436447},
    eprint = {https://pubs.aip.org/aip/jcp/article-pdf/69/10/4357/18914764/4357\_1\_online.pdf},
}

@article{xe-excimer-tdep,
doi = {10.1088/0953-4075/43/23/235210},
url = {https://dx.doi.org/10.1088/0953-4075/43/23/235210},
year = {2010},
month = {nov},
publisher = {},
volume = {43},
number = {23},
pages = {235210},
author = {F Marchal and N Sewraj and G Jabbour and P Rodriguez Akerreta and G Ledru},
title = {Temperature dependence of xenon excimer formations using two-photon absorption laser-induced fluorescence},
journal = {Journal of Physics B: Atomic, Molecular and Optical Physics}
}

@article{Chepel_2013,
   title={Liquid noble gas detectors for low energy particle physics},
   volume={8},
   ISSN={1748-0221},
   url={http://dx.doi.org/10.1088/1748-0221/8/04/R04001},
   DOI={10.1088/1748-0221/8/04/r04001},
   number={04},
   journal={Journal of Instrumentation},
   publisher={IOP Publishing},
   author={Chepel, V and Araújo, H},
   year={2013},
   month=apr, pages={R04001–R04001} }

@manual{getter,
    organization  = "SAES",
    title         = "MonoTorr® Phase I, Rare Gas and Nitrogen Gas Purifier, 5 slpm",
    number        = "PS3-MT3-R/N",
    year          =  2002,
    month         =  May,    
    note          = "S110-283, Rev. -, DCN 2146"
}

@manual{hamamatsu-pmt-handbook,
    organization  = "Hamamatsu Photonics K. K.",
    title         = "Photomultiplier tubes: basics and applications",
    edition       = "Third",
    year          =  2007,
}

@article{Antochi-2021,
doi = {10.1088/1748-0221/16/08/P08033},
url = {https://dx.doi.org/10.1088/1748-0221/16/08/P08033},
year = {2021},
month = {aug},
publisher = {IOP Publishing},
volume = {16},
number = {08},
pages = {P08033},
author = {V.C. Antochi and L. Baudis and J. Bollig and A. Brown and R. Budnik and D. Cichon and J. Conrad and A.D. Ferella and M. Galloway and L. Hoetzsch and S. Kazama and G. Koltman and H. Landsman and M. Lindner and J. Mahlstedt and T. Marrodán Undagoitia and B. Pelssers and G. Volta and O. Wack and J. Wulf},
title = {{Improved quality tests of R11410-21 photomultiplier tubes for the XENONnT experiment}},
journal = {Journal of Instrumentation}
}

@article{Lippincott_2025,
   title={HydroX, a light dark matter search with hydrogen-doped liquid xenon time projection chambers},
   volume={8},
   ISSN={2399-3650},
   url={http://dx.doi.org/10.1038/s42005-025-02168-0},
   DOI={10.1038/s42005-025-02168-0},
   number={1},
   journal={Communications Physics},
   publisher={Springer Science and Business Media LLC},
   author={Lippincott, W. H. and Nelson, H. N. and Akerib, D. S. and Amarasinghe, C. and Ames, A. and Araújo, H. M. and Bargemann, J. W. and Carmona-Benitez, M. C. and Coronel, R. and Dahl, C. E. and Dey, S. and Genovesi, J. and Haselschwardt, S. J. and Jacquet, E. and Khaitan, D. and Kodroff, D. and Kravitz, S. and Lorenzon, W. and Luitz, S. and Manalaysay, A. and Maupin, C. and Monzani, M. E. and Oliver-Mallory, K. C. and Perry, E. and Qie, Y. and Shutt, T. and Temples, D. J. and Trask, M. and Wang, A. and Wolfs, F. L. H. and Woodward, D. and Zhang, R. and Zhang, T.},
   year={2025},
   month=June }

@book{Rolandi:2008ujz,
    author = "Rolandi, Luigi and Riegler, Werner and Blum, Walter",
    title = "{Particle Detection with Drift Chambers}",
    doi = "10.1007/978-3-540-76684-1",
    isbn = "978-3-540-76683-4, 978-3-642-09538-2, 978-3-540-76684-1",
    publisher = "Springer",
    series = "Particle Acceleration and Detection",
    year = "2008"
}

@software{Magboltz_web,
  title={Magboltz: Transport of electrons in gas mixtures},
  author={Biagi, S},
  url={http://magboltz.web.cern.ch/magboltz/},
  year={2024}
}

@article{olivermallory2025,
      title={{Spectroscopy of VUV luminescence in dual-phase xenon detectors}}, 
      author={K. C. Oliver-Mallory and A. M. Baker and E. Jacquet and T. J. Sumner and H. M. Araujo},
      year={2025},
      eprint={arXiv:2512.20935},
      archivePrefix={arXiv},
      primaryClass={physics.ins-det},
      url={https://arxiv.org/abs/2512.20935}, 
}

@software{Garfield,
  title={Garfield++ software},
  author={H. Schindler and others},
  url={https://garfieldpp.docs.cern.ch},
  year={2024}
}

@article{Garfield_electroluminescence,
    author = "Oliveira, C. A. B. and others",
    title = "{A simulation toolkit for electroluminescence assessment in rare event experiments}",
    eprint = "1103.6237",
    archivePrefix = "arXiv",
    primaryClass = "physics.ins-det",
    doi = "10.1016/j.physletb.2011.07.081",
    journal = "Phys. Lett. B",
    volume = "703",
    pages = "217--222",
    year = "2011"
}

@article{Magboltz1999,
    author = "Biagi, S. F.",
    title = "{Monte Carlo simulation of electron drift and diffusion in counting gases under the influence of electric and magnetic fields}",
    doi = "10.1016/S0168-9002(98)01233-9",
    journal = "Nucl. Instrum. Meth. A",
    volume = "421",
    number = "1-2",
    pages = "234--240",
    year = "1999"
}

@article{Njoya:2019ldm,
    author = "Njoya, O. and others",
    title = "{Measurements of electron transport in liquid and gas Xenon using a laser-driven photocathode}",
    eprint = "1911.11580",
    archivePrefix = "arXiv",
    primaryClass = "physics.ins-det",
    doi = "10.1016/j.nima.2020.163965",
    journal = "Nucl. Instrum. Meth. A",
    volume = "972",
    pages = "163965",
    year = "2020"
}

@article{Acciarri_2010,
   title={Effects of Nitrogen contamination in liquid Argon},
   volume={5},
   ISSN={1748-0221},
   url={http://dx.doi.org/10.1088/1748-0221/5/06/P06003},
   DOI={10.1088/1748-0221/5/06/p06003},
   number={06},
   journal={Journal of Instrumentation},
   publisher={IOP Publishing},
   author={Acciarri, R and Antonello, M and Baibussinov, B and Baldo-Ceolin, M and Benetti, P and Calaprice, F and Calligarich, E and Cambiaghi, M and Canci, N and Carbonara, F and Cavanna, F and Centro, S and Cocco, A G and Pompeo, F Di and Fiorillo, G and Galbiati, C and Gallo, V and Grandi, L and Meng, G and Modena, I and Montanari, C and Palamara, O and Pandola, L and Mortari, G B Piano and Pietropaolo, F and Raselli, G L and Roncadelli, M and Rossella, M and Rubbia, C and Segreto, E and Szelc, A M and Ventura, S and Vignoli, C},
   year={2010},
   month=June, pages={P06003–P06003} }

@article{XENON10_2008,
  title = {{First Results from the XENON10 Dark Matter Experiment at the Gran Sasso National Laboratory}},
  author = {Angle, J. and others},
  collaboration = {XENON},
  journal = {Phys. Rev. Lett.},
  volume = {100},
  issue = {2},
  pages = {021303},
  numpages = {5},
  year = {2008},
  month = {Jan},
  publisher = {American Physical Society},
  doi = {10.1103/PhysRevLett.100.021303},
  url = {https://link.aps.org/doi/10.1103/PhysRevLett.100.021303}
}

@article{XENON100_2016,
   title={{XENON100 dark matter results from a combination of 477 live days}},
   collaboration = {XENON},
   volume={94},
   ISSN={2470-0029},
   url={http://dx.doi.org/10.1103/PhysRevD.94.122001},
   DOI={10.1103/physrevd.94.122001},
   number={12},
   journal={Physical Review D},
   publisher={American Physical Society (APS)},
   author={Aprile, E. and others},
   year={2016},
   month=Dec }

@article{LUX_2014,
   title={{First Results from the LUX Dark Matter Experiment at the Sanford Underground Research Facility}},
   collaboration = {LUX},
   volume={112},
   ISSN={1079-7114},
   url={http://dx.doi.org/10.1103/PhysRevLett.112.091303},
   DOI={10.1103/physrevlett.112.091303},
   number={9},
   journal={Physical Review Letters},
   publisher={American Physical Society (APS)},
   author={Akerib, D. S. and others },
   year={2014},
   month=Mar }

@article{PandaXII_2020,
   title={{Results of dark matter search using the full PandaX-II exposure}},
   collaboration={PandaX-II},
   volume={44},
   ISSN={2058-6132},
   url={http://dx.doi.org/10.1088/1674-1137/abb658},
   DOI={10.1088/1674-1137/abb658},
   number={12},
   journal={Chinese Physics C},
   publisher={IOP Publishing},
   author={Wang, Qiuhong and others},
   year={2020},
   month=Dec, pages={125001} }

@article{XENON1T_2018,
   title={{Dark Matter Search Results from a One Ton-Year Exposure of XENON1T}},
   collaboration={XENON},
   volume={121},
   ISSN={1079-7114},
   url={http://dx.doi.org/10.1103/PhysRevLett.121.111302},
   DOI={10.1103/physrevlett.121.111302},
   number={11},
   journal={Physical Review Letters},
   publisher={American Physical Society (APS)},
   author={Aprile, E. and others},
   year={2018},
   month=Sept }

@article{XENONnT_2025,
  title = {{WIMP Dark Matter Search Using a 3.1 Tonne-Year Exposure of the XENONnT Experiment}},
  author = {Aprile, E. and others},
  collaboration = {XENON},
  journal = {Phys. Rev. Lett.},
  volume = {135},
  issue = {22},
  pages = {221003},
  numpages = {9},
  year = {2025},
  month = {Nov},
  publisher = {American Physical Society},
  doi = {10.1103/msw4-t342},
  url = {https://link.aps.org/doi/10.1103/msw4-t342}
}

@article{PandaX-4T_2025,
  title = {{Dark Matter Search Results from $1.54\text{ }\text{ }\mathrm{Tonne}\ifmmode\cdot\else\textperiodcentered\fi{}\mathrm{Year}$ Exposure of PandaX-4T}},
  author = {Bo, Zihao and others},
  collaboration = {PandaX},
  journal = {Phys. Rev. Lett.},
  volume = {134},
  issue = {1},
  pages = {011805},
  numpages = {8},
  year = {2025},
  month = {Jan},
  publisher = {American Physical Society},
  doi = {10.1103/PhysRevLett.134.011805},
  url = {https://link.aps.org/doi/10.1103/PhysRevLett.134.011805}
}

@article{LZ_2025,
   title="{Dark Matter Search Results from 4.2 Tonne-Years of Exposure of the LUX-ZEPLIN (LZ) Experiment}",
   collaboration={LZ},
   volume={135},
   ISSN={1079-7114},
   url={http://dx.doi.org/10.1103/4dyc-z8zf},
   DOI={10.1103/4dyc-z8zf},
   number={1},
   journal={Physical Review Letters},
   publisher={American Physical Society (APS)},
   author={Aalbers, J. and others},
   year={2025}}

@article{LZ:2025igz,
    author = "Akerib, D. S. and others",
    collaboration = "LZ",
    title = "{Searches for Light Dark Matter and Evidence of Coherent Elastic Neutrino-Nucleus Scattering of Solar Neutrinos with the LUX-ZEPLIN (LZ) Experiment}",
    eprint = "2512.08065",
    archivePrefix = "arXiv",
    primaryClass = "hep-ex",
    doi = "10.1103/jvqf-njpj",
    journal = "Phys. Rev. Lett.",
    volume = "137",
    number = "9",
    pages = "091806",
    year = "2026"
}

@article{szydagis2022review,
    author = "Szydagis, M. and others",
    title = "{A review of NEST models for liquid xenon and an exhaustive comparison with other approaches}",
    eprint = "2211.10726",
    archivePrefix = "arXiv",
    primaryClass = "hep-ex",
    doi = "10.3389/fdest.2024.1480975",
    journal = "Front. Detect. Sci. Tech.",
    volume = "2",
    pages = "1480975",
    year = "2024"
}

@article{solubility_ethane,
  title={Thermodynamics of Liquid Mixtures of Xenon with Alkanes: (Xenon + Ethane) and (Xenon + Propane)},
  author={Eduardo J. M. Filipe and Edmundo Gomes de Azevedo and Lu{\'i}s F. G. Martins and Andreia Soares and Jorge C. G. Calado and Clare McCabe§ and and George Jackson},
  journal={Journal of Physical Chemistry B},
  year={2000},
  volume={104},
  pages={1315-1321},
  url={https://api.semanticscholar.org/CorpusID:619547}
}

@article{solubility_methane,
    author = {Dias, Lino M. B. and Filipe, Eduardo J. M. and McCabe, Clare and Calado, Jorge C. G.},
    title = {Thermodynamics of Liquid (Xenon + Methane) Mixtures},
    journal = {The Journal of Physical Chemistry B},
    volume = {108},
    number = {22},
    pages = {7377-7381},
    year = {2004},
    month = {05},
    issn = {1520-6106},
    doi = {10.1021/jp037070n},
    url = {https://doi.org/10.1021/jp037070n}
}

@article{solubility_butane,
    author = {Filipe, Eduardo J. M. and Martins, Luís F. G. and Calado, Jorge C. G. and McCabe, Clare and Jackson, George},
    title = {Thermodynamics of Liquid Mixtures of Xenon with Alkanes: (Xenon + n-Butane) and
(Xenon + Isobutane)},
    journal = {The Journal of Physical Chemistry B},
    volume = {104},
    number = {6},
    pages = {1322-1325},
    year = {2000},
    month = {01},
    issn = {1520-6106},
    doi = {10.1021/jp992801y},
    url = {https://doi.org/10.1021/jp992801y},
    eprint = {https://pubs.acs.org/jpcbfk/article-pdf/104/6/1322/41824382/jp992801y.pdf},
}

@article{xenon_light,
    author = {Jortner, Joshua and Meyer, Lothar and Rice, Stuart A. and Wilson, E. G.},
    title = {{Localized Excitations in Condensed Ne, Ar, Kr, and Xe}},
    journal = {The Journal of Chemical Physics},
    volume = {42},
    number = {12},
    pages = {4250-4253},
    year = {1965},
    month = {06},
    issn = {0021-9606},
    doi = {10.1063/1.1695927},
    url = {https://doi.org/10.1063/1.1695927}
}

@article{LZ_2023,
  title = {{First Dark Matter Search Results from the LUX-ZEPLIN (LZ) Experiment}},
  author = {Aalbers, J. and others},
  collaboration = {LZ},
  journal = {Phys. Rev. Lett.},
  volume = {131},
  issue = {4},
  pages = {041002},
  numpages = {11},
  year = {2023},
  month = {Jul},
  publisher = {American Physical Society},
  doi = {10.1103/PhysRevLett.131.041002},
  url = {https://link.aps.org/doi/10.1103/PhysRevLett.131.041002}
}

@article{CHEN2025789,
title = {Hydrogen trapping and embrittlement in metals – A review},
journal = {International Journal of Hydrogen Energy},
volume = {136},
pages = {789-821},
year = {2025},
issn = {0360-3199},
doi = {https://doi.org/10.1016/j.ijhydene.2024.04.076},
url = {https://www.sciencedirect.com/science/article/pii/S0360319924013326},
author = {Yi-Sheng Chen and Chao Huang and Pang-Yu Liu and Hung-Wei Yen and Ranming Niu and Patrick Burr and Katie L. Moore and Emilio Martínez-Pañeda and Andrej Atrens and Julie M. Cairney}
}

@article{XENON_radon_red,
  title = {{Radon Removal in XENONnT down to the Solar Neutrino Level}},
  author = {Aprile, E. and others},
  collaboration = {XENON},
  journal = {Phys. Rev. X},
  volume = {15},
  issue = {3},
  pages = {031079},
  numpages = {14},
  year = {2025},
  month = {Sep},
  publisher = {American Physical Society},
  doi = {10.1103/zc1w-88p6},
  url = {https://link.aps.org/doi/10.1103/zc1w-88p6}
}

@article{Monteiro_2007,
doi = {10.1088/1748-0221/2/05/P05001},
url = {https://doi.org/10.1088/1748-0221/2/05/P05001},
year = {2007},
month = {may},
publisher = {},
volume = {2},
number = {05},
pages = {P05001},
author = {C M B Monteiro and L M P Fernandes and J A M Lopes and L C C Coelho and J F C A Veloso and J M F dos Santos and K Giboni and E Aprile},
title = {Secondary scintillation yield in pure xenon},
journal = {Journal of Instrumentation},
}

@article{osti_3229491,
  author       = {Renner, J. and Villamil, J. D. and López-March, N. and Mistry, K. and Novella, P. and Simón, A. and Álvarez, V. and Benlloch-Rodríguez, J. M. and Cid, M. and Cortes-Parra, C. and others},
  title        = {{Electroluminescence Yield Measurements in Xenon Gas with the NEXT-DEMO++ Detector}},
  url          = {https://www.osti.gov/biblio/3229491},
  eprint       = {arXiv:2604.15905},
  place        = {United States},
  year         = {2026},
  month        = {04}}

@article{NEXT:2018qyk,
    author = "Henriques, C. A. O. and others",
    collaboration = "NEXT",
    title = "{Electroluminescence TPCs at the Thermal Diffusion Limit}",
    eprint = "1806.05891",
    archivePrefix = "arXiv",
    primaryClass = "physics.ins-det",
    reportNumber = "FERMILAB-PUB-18-290-CD",
    doi = "10.1007/JHEP01(2019)027",
    journal = "JHEP",
    volume = "01",
    pages = "027",
    year = "2019"
}

@article{Faham_2015,
doi = {10.1088/1748-0221/10/09/P09010},
url = {https://doi.org/10.1088/1748-0221/10/09/P09010},
year = {2015},
month = {sep},
publisher = {},
volume = {10},
number = {09},
pages = {P09010},
author = {Faham, C.H. and Gehman, V.M. and Currie, A. and Dobi, A. and Sorensen, P. and Gaitskell, R.J.},
title = {{Measurements of wavelength-dependent double photoelectron emission from single photons in VUV-sensitive photomultiplier tubes}},
journal = {Journal of Instrumentation}
}

@article{SHANG20095435,
title = {{Determination of diffusion coefficients of hydrogen in fused silica between 296 and 523K by Raman spectroscopy and application of fused silica capillaries in studying redox reactions}},
journal = {Geochimica et Cosmochimica Acta},
volume = {73},
number = {18},
pages = {5435-5443},
year = {2009},
issn = {0016-7037},
doi = {https://doi.org/10.1016/j.gca.2009.06.001},
url = {https://www.sciencedirect.com/science/article/pii/S0016703709003822},
author = {Linbo Shang and I-Ming Chou and Wanjun Lu and Robert C. Burruss and Youxue Zhang}
}

@misc{NEST_240,
author = {{Szydagis, M., Brown, E., Carrara, N., Kamaha, A. C., Kozlova, E. S., McKinsey, D. N., McMichael, K., McMonigle, R., Mooney, M., Mueller, J., Mulhearn, M., Murray, W., Ni, K., Rischbieter, G. R. C., Trengove, K., Tunnell, C. D., Velan, V., Westerdale, S., and Zhong, M.}},
title = {{Noble Element Simulation Technique}},
url = {https://zenodo.org/records/8215927},
version = {2.4.0},
date = {2023-08-04}
}

@article{APRILE1991343,
title = {Measurements of the lifetime of conduction electrons in liquid xenon},
journal = {Nuclear Instruments and Methods in Physics Research Section A: Accelerators, Spectrometers, Detectors and Associated Equipment},
volume = {300},
number = {2},
pages = {343-350},
year = {1991},
issn = {0168-9002},
doi = {https://doi.org/10.1016/0168-9002(91)90446-W},
url = {https://www.sciencedirect.com/science/article/pii/016890029190446W},
author = {E. Aprile and R. Mukherjee and M. Suzuki}
}

@article{HERMS1999279,
title = {Hydrogen embrittlement of 316L type stainless steel},
journal = {Materials Science and Engineering: A},
volume = {272},
number = {2},
pages = {279-283},
year = {1999},
issn = {0921-5093},
doi = {https://doi.org/10.1016/S0921-5093(99)00319-6},
url = {https://www.sciencedirect.com/science/article/pii/S0921509399003196},
author = {E Herms and J.M Olive and M Puiggali}
}

@manual{diaphragm-pump,
    organization  = "KNF Neuberger",
    title         = "Operating Instructions: Diaphragm Gas Sampling Pumps",
    number        = "N0150.3.12",
    year          =  2007,
    month         =  Apr,
}

@article{LINEHAN2022165955,
title = {Design and production of the high voltage electrode grids and electron extraction region for the LZ dual-phase xenon time projection chamber},
journal = {Nuclear Instruments and Methods in Physics Research Section A: Accelerators, Spectrometers, Detectors and Associated Equipment},
volume = {1031},
pages = {165955},
year = {2022},
issn = {0168-9002},
doi = {https://doi.org/10.1016/j.nima.2021.165955},
url = {https://www.sciencedirect.com/science/article/pii/S0168900221009062},
author = {R. Linehan and R.L. Mannino and A. Fan and C.M. Ignarra and S. Luitz and K. Skarpaas and T.A. Shutt and D.S. Akerib and S.K. Alsum and T.J. Anderson and H.M. Araújo and M. Arthurs and H. Auyeung and A.J. Bailey and T.P. Biesiadzinski and M. Breidenbach and J.J. Cherwinka and R.A. Conley and J. Genovesi and M.G.D. Gilchriese and A. Glaenzer and T.G. Gonda and K. Hanzel and M.D. Hoff and W. Ji and A.C. Kaboth and S. Kravitz and N.R. Kurita and A.R. Lambert and K.T. Lesko and W. Lorenzon and P.A. Majewski and E.H. Miller and M.E. Monzani and K.J. Palladino and B.N. Ratcliff and J.S. Saba and D. Santone and G.W. Shutt and K. Stifter and M. Szydagis and A. Tomás and J. Va’vra and W.L. Waldron and R.C. Webb and R.G. White and T.J. Whitis and K. Wilson and W.J. Wisniewski}
}

@article{XENONnT_B8,
  title = {{Probing the Solar $^{8}\mathrm{B}$ Neutrino Fog with XENONnT}},
  collaboration = {XENON},
  author = {Aprile, E. and Aalbers, J. and Abe, K. and Abu Rmeileh, M. M. and Adrover, M. and Ahmed Maouloud, S. and Althueser, L. and Andrieu, B. and Angelino, E. and Ant{\'o}n Martin, D. and Armbruster, S. R. and Arneodo, F. and Baudis, L. and Bazyk, M. and Beligotti, V. and Bellagamba, L. and Biondi, R. and Bismark, A. and Boese, K. and Braun, R. M. and Bruni, G. and Budnik, R. and Cai, C. and Capelli, C. and Cardoso, J. M. R. and Cimental Ch{\'a}vez, A. P. and Colijn, A. P. and Conrad, J. and Cuenca-Garc{\'{\i}}a, J. J. and D'Andrea, V. and Daniel Garcia, L. C. and Decowski, M. P. and Deisting, A. and Di Donato, C. and Di Gangi, P. and Diglio, S. and Eitel, K. and el Morabit, S. and Elleboro, R. and Elykov, A. and Ferella, A. D. and Ferrari, C. and Fischer, H. and Flehmke, T. and Flierman, M. and Frankel, R. and Fuchs, D. and Fulgione, W. and Fuselli, C. and Gao, F. and Giacomobono, R. and Girard, F. and Glade-Beucke, R. and Grandi, L. and Grigat, J. and Guan, H. and Guida, M. and Gyorgy, P. and Hammann, R. and Hils, C. and Hoetzsch, L. and Hood, N. F. and Iacovacci, M. and Itow, Y. and Jakob, J. and Joerg, F. and Kaminaga, Y. and Kara, M. and Kazama, S. and Kharbanda, P. and Kobayashi, M. and Koke, D. and Kooshkjalali, K. and Kopec, A. and Kozlova, E. and Landsman, H. and Lang, R. F. and Levinson, L. and Li, A. and Li, H. and Li, I. and Li, S. and Liang, S. and Liang, Z. and Lin, Y.-T. and Lindemann, S. and Lindner, M. and Liu, K. and Liu, M. and Lombardi, F. and Lopes, J. A. M. and Lucchetti, G. M. and Luce, T. and Ma, Y. and Macolino, C. and Madduri, G. C. and Mahlstedt, J. and Marignetti, F. and Marrod{\'a}n Undagoitia, T. and Martens, K. and Masbou, J. and Mastroianni, S. and Mazza, V. and Merz, J. and Messina, M. and Michel, A. and Miuchi, K. and Miyata, R. and Molinario, A. and Moriyama, S. and Murra, M. and M{\"u}ller, J. and Ni, K. and Oba Ishikawa, C. T. and Oberlack, U. and Otsuzuki, K. and Ouahada, S. and Paetsch, B. and Pan, Y. and Pellegrini, Q. and Peres, R. and Pienaar, J. and Pierre, M. and Plante, G. and Pollmann, T. R. and Pompa, F. and Prajapati, A. and Principe, L. and Qin, J. and Ram{\'{\i}}rez Garc{\'{\i}}a, D. and Ravindran, A. and Razeto, A. and Singh, R. and Sanchez, L. and dos Santos, J. M. F. and Sarnoff, I. and Sartorelli, G. and Schiller, M. T. and Schulte, P. and Schulze Ei{\ss{}}ing, H. and Schumann, M. and Scotto Lavina, L. and Selvi, M. and Semeria, F. and Semler, F. N. and Shagin, P. and Shi, S. and Simgen, H. and Song, Z. and Stevens, A. and Szyszka, C. and Takeda, A. and Takeuchi, Y. and Tan, P.-L. and Thers, D. and Trinchero, G. and Tunnell, C. D. and Valerius, K. and Vecchi, S. and Vetter, S. and Volta, G. and von Krosigk, B. and Weinheimer, C. and Wenz, D. and Wittweg, C. and Wu, V. H. S. and Xing, Y. and Xu, D. and Xu, Z. and Yamashita, M. and Yang, J. and Yang, L. and Ye, J. and Yoshida, M. and Yuan, L. and Zavattini, G. and Zhao, Y. and Zhong, M. and Zhu, T.},
  journal = {Phys. Rev. Lett.},
  volume = {137},
  issue = {9},
  pages = {091807},
  numpages = {11},
  year = {2026},
  month = {Aug},
  publisher = {American Physical Society},
  doi = {10.1103/xvpn-w3q9},
  url = {https://link.aps.org/doi/10.1103/xvpn-w3q9}
}

@article{PandaX_B8,
  title = {{First Indication of Solar $^{8}\mathrm{B}$ Neutrinos through Coherent Elastic Neutrino-Nucleus Scattering in PandaX-4T}},
  collaboration = {PandaX},
  author = {Bo, Zihao and Chen, Wei and Chen, Xun and Chen, Yunhua and Cheng, Zhaokan and Cui, Xiangyi and Fan, Yingjie and Fang, Deqing and Gao, Zhixing and Geng, Lisheng and Giboni, Karl and Guo, Xunan and Guo, Xuyuan and Guo, Zichao and Han, Chencheng and Han, Ke and He, Changda and He, Jinrong and Huang, Di and Huang, Houqi and Huang, Junting and Hou, Ruquan and Hou, Yu and Ji, Xiangdong and Ji, Xiangpan and Ju, Yonglin and Li, Chenxiang and Li, Jiafu and Li, Mingchuan and Li, Shuaijie and Li, Tao and Li, Zhiyuan and Lin, Qing and Liu, Jianglai and Lu, Congcong and Lu, Xiaoying and Luo, Lingyin and Luo, Yunyang and Ma, Wenbo and Ma, Yugang and Mao, Yajun and Meng, Yue and Ning, Xuyang and Pang, Binyu and Qi, Ningchun and Qian, Zhicheng and Ren, Xiangxiang and Shan, Dong and Shang, Xiaofeng and Shao, Xiyuan and Shen, Guofang and Shen, Manbin and Sun, Wenliang and Tao, Yi and Wang, Anqing and Wang, Guanbo and Wang, Hao and Wang, Jiamin and Wang, Lei and Wang, Meng and Wang, Qiuhong and Wang, Shaobo and Wang, Siguang and Wang, Wei and Wang, Xiuli and Wang, Xu and Wang, Zhou and Wei, Yuehuan and Wu, Weihao and Wu, Yuan and Xiao, Mengjiao and Xiao, Xiang and Xiong, Kaizhi and Xu, Yifan and Yao, Shunyu and Yan, Binbin and Yan, Xiyu and Yang, Yong and Ye, Peihua and Yu, Chunxu and Yuan, Ying and Yuan, Zhe and Yun, Youhui and Zeng, Xinning and Zhang, Minzhen and Zhang, Peng and Zhang, Shibo and Zhang, Shu and Zhang, Tao and Zhang, Wei and Zhang, Yang and Zhang, Yingxin and Zhang, Yuanyuan and Zhao, Li and Zhou, Jifang and Zhou, Jiaxu and Zhou, Jiayi and Zhou, Ning and Zhou, Xiaopeng and Zhou, Yubo and Zhou, Zhizhen},
  collaboration = {PandaX Collaboration},
  journal = {Phys. Rev. Lett.},
  volume = {133},
  issue = {19},
  pages = {191001},
  numpages = {9},
  year = {2024},
  month = {Nov},
  publisher = {American Physical Society},
  doi = {10.1103/PhysRevLett.133.191001},
  url = {https://link.aps.org/doi/10.1103/PhysRevLett.133.191001}
}

@misc{comsol_multiphysics,
  author = {{COMSOL AB}},
  title = {COMSOL Multiphysics\textsuperscript{\textregistered}},
  version = {2027},
  year = {2026},
  url = {https://www.comsol.com},
  address = {Stockholm, Sweden}
}

@article{acc_LZ,
      title={{Modeling the accidental coincidence background for low-energy nuclear-recoil searches with the LUX-ZEPLIN experiment}}, 
      collaboration={LZ},
      year={2026},
      eprint={arXiv:2612.11993},
      archivePrefix={arXiv},
      primaryClass={hep-ex},
      url={https://arxiv.org/abs/2612.11993}, 
}

\end{document}